\documentclass[11pt,letterpaper]{article}
\usepackage[T1]{fontenc}
\usepackage[utf8]{inputenc}
\usepackage[margin=1in]{geometry}
\usepackage{amsmath,amssymb,amsthm,mathtools,bm}
\usepackage{graphicx,booktabs,longtable,tabularx,array,enumitem}
\usepackage[round,authoryear]{natbib}
\usepackage{microtype,needspace}
\usepackage[hidelinks]{hyperref}
\newtheorem{theorem}{Theorem}[section]
\newtheorem{proposition}[theorem]{Proposition}

\newtheorem{corollary}[theorem]{Corollary}
\newtheorem{assumption}{Assumption}
\theoremstyle{definition}
\newtheorem{definition}{Definition}[section]
\newtheorem{example}{Example}[section]
\theoremstyle{remark}
\newtheorem{remark}{Remark}[section]

\hypersetup{pdfauthor={Aislinn Sullivan, Debarghya Mukherjee, AmirEmad Ghassami},pdftitle={Debiased Causal Effect Estimation under Network Interference}}

\title{\bfseries Debiased Causal Effect Estimation under\\ Network Interference}
\author{Aislinn Sullivan, Debarghya Mukherjee, AmirEmad Ghassami\thanks{Corresponding author: AmirEmad Ghassami (Email: \texttt{ghassami@bu.edu})}\\
\normalsize Department of Mathematics and Statistics, Boston University}
\date{}
\begin{document}
\maketitle
\begin{abstract}
In randomized experiments, interference arises when the treatment assigned to one unit can affect the outcomes of other units. We propose a debiased estimator of the average effect of treating all intervention units versus none in bipartite experiments. We assume that outcomes are linear in known weighted averages of neighbors' treatments, with unit-specific intercepts and slopes. For each outcome unit, we reserve independent randomization blocks and use the resulting exposure variation to correct an initial slope estimate. We estimate mean outcomes and slopes using only information unaffected by the reserved assignments. This information can include outcomes of units that share intervention neighbors. We establish exact design-unbiasedness even in a single connected network, regardless of the accuracy of the local estimates. Under independent Bernoulli assignment, we show when local ridge adjustment reduces variance relative to the exposure-reweighted linear estimator. Across independent interference components, we learn to combine prespecified estimators without introducing bias. We give conditions for asymptotic normality and asymptotically valid confidence intervals. We also show when the learned estimator attains the smallest limiting scaled mean squared error among fixed convex combinations of the candidates.
\end{abstract}

\section{Introduction}\label{sec:introduction}

Consider a randomized school intervention in which selected students
receive invitations to a program that encourages them to take public
positions against bullying and other forms of peer conflict. An invited
student may influence several friends, changing how each perceives
conflict at school. If students with common friends report similar
experiences, one student's response may help predict another's. We ask
how to use these predictions to estimate the effect of peer invitations
with small or no bias and with high precision. A common approach to
improving precision is to fit a prediction rule on one subset of units
and use it to adjust an effect estimate in another. With independent
treatment assignments and no interference, this sample split keeps the
training outcomes independent of the assignments used for evaluation.
Consequently, we can treat the fitted prediction rule as fixed when
analyzing the evaluation sample. Yet in the school example, a
single invitation can affect students in both the training and evaluation
subsets. Splitting students therefore need not separate the fitted
predictor from the assignments used to estimate the effect. One solution
is to exclude all training outcomes affected by any invitation that can
influence the student under study. But this can discard much of the
information useful for prediction. Therefore, a natural question is
whether we can retain some of these outcomes for prediction while
preserving exact design-unbiasedness.

We study bipartite experiments in which assignments to intervention
units determine exposures for a potentially different set of outcome
units.
In the school example, students whose invitation status is randomized
constitute the intervention units, while students whose perceptions of
conflict are measured constitute the outcome units. The same student
may appear on both sides of the bipartite graph.
We assume that each outcome is a linear function of a known weighted average
of its intervention neighbors' treatments, with an intercept and slope
that can vary across outcome units. Our target is the average total
treatment effect (ATTE), the average change in outcomes between
treating all intervention units and treating none \citep{ugander2013}.
In the school example, this is the average change in students'
perceptions of conflict at school when we move from inviting no eligible
students to inviting all eligible students to the program.
We assume that the exposure weights are nonnegative and sum to one
for each outcome unit. Consequently, treating all intervention units
instead of none increases each outcome unit's exposure from zero to one,
so the ATTE equals the average exposure slope. 

For this setting, \citet{harshaw2023} proposed the exposure-reweighted linear
(ERL) estimator which is design-unbiased for this effect. We propose an alternative \emph{debiased} estimator which seeks to improve precision using local estimates
of each unit's mean outcome under randomization and its exposure
slope. The term debiased refers to correcting potential bias
in the initial slope estimates.
A key idea of our approach is to \emph{reserve}, for each outcome unit,
some or all of the independently randomized blocks of intervention units
that contribute to variation in its exposure. We use only information
unaffected by the reserved assignments to estimate the unit's mean
outcome and exposure slope via \emph{local estimators}. We then use the exposure variation generated
by the reserved blocks to correct the initial slope estimate.
For local estimators, we consider simple local averages, ridge regression, and graph-based
estimation. Ridge regression shrinks the local intercept and slope
toward a common center, a pair of values for the mean outcome and
exposure slope shared across units. Graph-based estimation also
borrows information across units expected to have similar responses. For example, students who share
friends may report similar levels of conflict, while students in
the same grade may respond similarly to their peers' invitations.

Our theoretical contributions are threefold. First, we establish exact
design-unbiasedness for the ATTE even in a single connected network,
regardless of the accuracy of the local estimates. Second, we derive an
exact decomposition of each corrected score's conditional mean squared
error. It shows how local estimation errors interact with the exposure
variation reserved for bias correction. Under independent Bernoulli
assignment, we show when local ridge adjustment reduces the variance of
the ATTE estimator relative to ERL, allowing for heterogeneous
responses, unequal exposure weights, and unequal treatment
probabilities. Third, we learn a common center and weights for
combining candidate estimators across independent interference
components without introducing bias. We bound the excess training risk
and give conditions for asymptotic normality of the learned estimator
and for asymptotically valid confidence intervals. Under conditions
linking training and evaluation risks, the learned estimator's mean
squared error, scaled by the number of components, converges to the
smallest limit attainable by a fixed convex combination of the
candidates.

The rest of the paper is organized as follows.
After reviewing related work, we introduce the debiased estimator and
study its precision in Section~\ref{jt:method}. Subsection~\ref{jt:predictors}
describes the local estimators. Section~\ref{jt:learning} shows how to
combine candidate estimators across independent interference components.
In Subsection~\ref{jt:stability-section}, we give conditions for asymptotic
normality of the learned estimator and construct confidence intervals. We conclude in
Section~\ref{sec:conclusion}.

\subsection{Related Work}\label{sec:related}
Design-based analyses of interference distinguish the randomization
design, the mapping from assignments to exposures, and the causal
estimand \citep{aronow2017}. In the linear exposure-response model of
\citet{harshaw2023}, ERL is unbiased for the ATTE whenever each
outcome unit's exposure has positive variance, even if the design
rules out exposures of zero and one. \citet{harshaw2026riesz} develop
a general design-based framework for unbiased estimation of linear
causal functionals using Riesz representers. Under independent
Bernoulli assignment, \citet{cortez2023} develop SNIPE, an unbiased
estimator of the total treatment effect when outcomes are low-order
polynomials in the treatment assignments of neighboring units.

Approaches to prediction-assisted adjustment in randomized experiments
include leave-one-out estimation \citep{wu2018}, cross-estimation
\citep{wager2016crossestimation}, and conditional cross-fitting
\citep{lu2025crossfit}. For dependent data, \citet{cao2025stability}
give conditions on learner consistency and stability under which
double machine learning is valid without cross-fitting. In neighborhood-excluded
cross-fitting, \citet{yu2026} omit from training any outcome that may
depend on an assignment entering an evaluation unit's Horvitz--Thompson
weight. For the effect of treating all units versus none, this weight
depends on all assignments in the unit's neighborhood, including its
own. Under our linear exposure-response model, we can base the
correction weight on a subset of the blocks that determine a unit's
exposure. The score remains unbiased for the same individual effect
as long as the reserved blocks generate positive conditional exposure
variance. Even when two units share intervention neighbors,
one unit's outcome can inform the other's local estimates if the
reserved assignments cannot affect that outcome. We study when the
gain from retaining additional observations outweighs the loss of
exposure variation available for correction.

Studies of observational networks address confounding of individual
and neighborhood exposures \citep{forastiere2021} and use targeted
estimation \citep{ogburn2024} or orthogonal scores
\citep{emmenegger2025} for inference from a single network.
Under partial interference,
\citet{liu2019partial} develop doubly robust estimators, and
\citet{park2022} derive semiparametric efficiency bounds and
cross-fitted estimators. In our randomized setting, we treat potential
outcomes as fixed and use the known assignment law to correct bias
under the linear exposure-response model.

Several studies focus on improving precision under interference.
\citet{chin2019} estimates the global treatment effect by predicting
outcomes under universal treatment and universal control. Other
approaches use covariates derived from the network \citep{han2023}
or design-based regression adjustment \citep{gao2025}.
Under approximate neighborhood interference
\citep{leung2022}, \citet{lu2026auxiliary} study adjustment with
auxiliary variables that may depend on treatment assignments.
\citet{wang2026noharm} choose adjustment coefficients to maximize
estimated variance reduction under low-order interference, and
\citet{shi2026gauger} use graph-weighted exposure-level residualization.
We use the sample variance of scaled estimates across independent
training components to learn a convex combination of candidate
estimators. The candidates can differ in their reservation rules,
local estimation procedures, or both.

\section{Partial Conditioning And Calibrated Local Estimation}
\label{jt:method}

\subsection{Experiment And Estimand}
Let $Z\in\{0,1\}^{N}$ denote assignments to $N$ intervention units under a known
randomization law $\mathcal D$, with $Z_j=1$ for treatment and $Z_j=0$ for
control. There are $n$ outcome units. A fixed,
pretreatment matrix $W=(w_{ij})$ has nonnegative entries and unit row sums,
and defines exposure $X_i(Z)=\sum_jw_{ij}Z_j$. We assume the fixed
potential outcome model
\begin{equation}
 Y_i^{(z)}=\alpha_i+\beta_i X_i(z),\qquad i=1,\ldots,n.
 \label{jt:schedule}
\end{equation}
Here $Y_i^{(z)}$ is unit $i$'s potential outcome under assignment vector $z$,
$\alpha_i$ is its outcome at zero exposure, and $\beta_i$ is its exposure
slope. We abbreviate the realized exposure $X_i(Z)$ as $X_i$ and write
$Y_i=Y_i^{(Z)}$ for the observed outcome.
The exposure restriction states that assignments with the same weighted
exposure have the same outcome; the linearity restriction states how that
outcome changes with exposure. Write
\[
 \mu_i=\mathbb E_{\mathcal D}X_i,\quad
 v_i=\operatorname{Var}_{\mathcal D}(X_i)>0,\quad
 t_i=X_i-\mu_i,\quad g_i=\alpha_i+\mu_i\beta_i,
\]
where, for each outcome unit, the centered exposure
$t_i$ measures how far its observed exposure is from its
mean $\mu_i$ under the randomization design, and $v_i>0$ is the exposure
variance under that design. Thus $g_i=\mathbb E_{\mathcal D}Y_i$ is unit
$i$'s mean outcome under randomization. Below, \emph{mean outcome} refers
to this expectation over treatment assignments.
Then the observed outcome satisfies $Y_i=g_i+\beta_i t_i$.

Since the randomization law $\mathcal D$ and the exposure matrix $W$
are known, both $\mu_i$ and $v_i$ can be computed prior to treatment
assignment. Specifically, letting $\pi_j=\Pr_{\mathcal D}(Z_j=1)$ and
$\pi_{jk}=\Pr_{\mathcal D}(Z_j=1,Z_k=1)$, with $\pi_{jj}=\pi_j$, we have
\[
 \mu_i=\sum_{j=1}^N w_{ij}\pi_j,
 \qquad
 v_i=\sum_{j=1}^N\sum_{k=1}^N
       w_{ij}w_{ik}(\pi_{jk}-\pi_j\pi_k).
\]
These expressions accommodate dependence among treatment assignments
under the randomization design.

Throughout, the graph, arrays of mean outcomes and exposure slopes,
and observation set are fixed, and probability refers to the assignment
law. Our target is the average total treatment effect (ATTE), the average
causal effect on the outcome units of assigning treatment to all intervention
units rather than none. It is defined by
\[
 \tau_n=\frac1n\sum_{i=1}^n
 \left\{Y_i^{(\boldsymbol{1}_N)}-Y_i^{(\boldsymbol{0}_N)}\right\},
\]
where $\boldsymbol{1}_N$ and $\boldsymbol{0}_N$ denote the assignment vectors
in which all $N$ intervention units receive treatment and control, respectively.
Because the exposure weights sum to one for each outcome unit,
$X_i(\boldsymbol{1}_N)=1$ and $X_i(\boldsymbol{0}_N)=0$.
Under the linear model~\eqref{jt:schedule}, the individual causal contrast is
therefore $Y_i^{(\boldsymbol{1}_N)}-Y_i^{(\boldsymbol{0}_N)}=\beta_i$,
and the ATTE reduces to
\[
 \tau_n=\frac1n\sum_{i=1}^n\beta_i.
\]
\cite{harshaw2023} introduced the exposure-reweighted linear (ERL)
estimator. Define the
randomization-based weight $q_i=t_i/v_i$. The estimator is
\[
 \widehat\tau_{\rm ERL}=\frac1n\sum_{i=1}^n q_iY_i.
\]
The design identities $\mathbb E_{\mathcal D}q_i=0$ and
$\mathbb E_{\mathcal D}(q_it_i)=1$ imply
$\mathbb E_{\mathcal D}(q_iY_i)=\beta_i$ under
model~\eqref{jt:schedule}, so $\widehat\tau_{\rm ERL}$ is unbiased for
$\tau_n$.

We represent the experiment by independent \emph{randomization blocks}
$U_1,\ldots,U_B$, each containing the assignment record for one independently
randomized unit or collection of units. A randomization block can be a single Bernoulli
assignment, a cluster assignment, or the entire assignment vector in a
fixed-count stratum. For example, random selection of a fixed number of
students within a stratum generates its invitation-assignment vector; that
vector forms one randomization block when selections are independent across
strata. Dependence within a randomization block is unrestricted.
Let $\mathcal B_i$ denote the set of indices of the randomization blocks
that determine variation in $X_i$. These are the blocks that
govern at least one assignment $Z_j$ with $w_{ij}\ne0$ and whose weighted
contribution to $X_i$ can vary under the design. Outcome units with no
intervention neighbors in common can still have dependent exposures if
their neighbors' assignments belong to the same randomization block. For example, suppose exactly one of two eligible students $j$ and $k$
is randomly selected for invitation.
An outcome unit linked only to $j$ has exposure $Z_j$, while another linked
only to $k$ has exposure $Z_k$. Although their intervention-neighbor sets
are disjoint, $Z_j+Z_k=1$, so observing one exposure determines the other.
All exclusions below therefore operate on entire randomization blocks to
account for dependence built into the assignment design. Reserving a
randomization block means reserving all assignments it contains; we refer
to these collectively as the reserved assignments.

\subsection{Reserving Exposure Variation}
\label{jt:reservation-construction}
For outcome unit $i$, we choose a nonempty set of randomization blocks
$\mathcal V_i\subseteq\mathcal B_i$ whose exposure variation will be
\emph{reserved} for correcting estimation errors. The remaining randomization
blocks are \emph{unreserved}, and their realized assignments may be used
for estimating $g_i$ and $\beta_i$. The choice of reserved blocks is
specific to outcome unit $i$. We may reserve all or only a subset of the
randomization blocks that contribute to variation in $X_i$. Note that a randomization block
can be reserved for one unit and unreserved for another, and we do not require
one common division of all blocks into reserved and unreserved blocks.
We first consider the case in which $\mathcal V_i$ is fixed using only
the design and pretreatment information. Later in this subsection, we
allow the choice of $\mathcal V_i$ to depend on training data from other
independent interference components.

Let
\[
 \mathcal F_{-\mathcal V_i}=\sigma(U_b:b\notin\mathcal V_i)
\]
denote the information generated by all unreserved randomization blocks.
The subscript $-\mathcal V_i$ indicates that the reserved blocks are
excluded. Thus, $\mathcal V_i$ is a set of block indices, whereas
$\mathcal F_{-\mathcal V_i}$ is the information available for estimating
$g_i$ and $\beta_i$.
Conditioning on this information holds the unreserved assignments fixed
while leaving the reserved assignments random. An observed outcome $Y_j$
can be used for this local estimation if changing the reserved assignments,
while holding all other assignments fixed, cannot change that outcome
(i.e., if $Y_j$ is $\mathcal F_{-\mathcal V_i}$-measurable). Under the assumed
response model, such outcomes are functions of the unreserved assignments.
Define
\begin{equation}
 \begin{aligned}
 \mu_i^V&=\mathbb E(X_i\mid\mathcal F_{-\mathcal V_i}),
 & v_i^V&=\operatorname{Var}(X_i\mid\mathcal F_{-\mathcal V_i})>0,\\
 t_i^V&=X_i-\mu_i^V,
 & q_i^V&=\frac{t_i^V}{v_i^V}.
 \end{aligned}
 \label{jt:reserved}
\end{equation}
Here $t_i^V$ is the exposure centered at its conditional mean $\mu_i^V$.
The superscript $V$ indicates that these quantities depend on the choice
of reserved randomization blocks $\mathcal V_i$, while the conditioning
is on the unreserved randomization blocks.

Both $\mu_i^V$ and $v_i^V$ are also directly computable. To see this,
let $b(j)$ denote the index of the randomization block containing the
assignment of intervention unit $j$. We can then write
\[
 X_i=\sum_{b=1}^B X_{ib},
 \qquad
 X_{ib}=\sum_{j:\,b(j)=b}w_{ij}Z_j,
\]
where $X_{ib}$ is the weighted contribution of randomization block $b$
to the exposure of outcome unit $i$. Conditioning on
$\mathcal F_{-\mathcal V_i}$ fixes the unreserved contributions without
changing the distribution of the independent reserved blocks. Consequently,
\[
 \begin{aligned}
 \mu_i^V
 &=\sum_{b\notin\mathcal V_i}X_{ib}
   +\sum_{b\in\mathcal V_i}\mathbb E_{\mathcal D}[X_{ib}],\\
 v_i^V
 &=\sum_{b\in\mathcal V_i}\operatorname{Var}_{\mathcal D}(X_{ib}).
 \end{aligned}
\]
The expectations and variances appearing in these expressions are
determined by the known randomization design and exposure weights. Thus,
for a fixed reservation, $\mu_i^V$ is computable once the unreserved
assignments are observed, whereas $v_i^V$ is computable prior to treatment
assignment.
The unbiasedness argument below also applies more generally when the
conditional variance depends on the realized unreserved assignments,
provided that it remains positive almost surely. In either case, the
purpose of reserving randomization blocks is to ensure that conditioning
on the unreserved assignments fixes the local estimates while preserving
exposure variation for bias correction.

The choice of which randomization blocks in $\mathcal B_i$ to reserve may
also use training data from other \emph{independent interference components}.

\begin{definition}[Independent interference components]
\label{jt:independent-components}
Let $\mathcal J_1,\ldots,\mathcal J_C$ partition the intervention units and
$I_1,\ldots,I_C$ partition the outcome units, with each $\mathcal J_c$
containing complete randomization blocks. Write
$Z_{\mathcal J_c}=(Z_j:j\in\mathcal J_c)$ for the assignment record in
component $c$. The pairs $(\mathcal J_c,I_c)$ are \emph{independent
interference components} if the records $Z_{\mathcal J_1},\ldots,
Z_{\mathcal J_C}$ are mutually independent under $\mathcal D$ and, for
every $i\in I_c$, both $X_i(z)$ and $Y_i^{(z)}$ depend on $z$ only through
$z_{\mathcal J_c}$. In particular, for any two assignment vectors,
\[
 z_{\mathcal J_c}=z'_{\mathcal J_c}
 \quad\Longrightarrow\quad
 X_i(z)=X_i(z')\ \text{and}\ Y_i^{(z)}=Y_i^{(z')},
 \qquad i\in I_c.
\]
Thus assignments in one component cannot affect exposures or outcomes in
another. A component may contain several randomization blocks.
The partition into independent interference components need not be
unique, since merging independent interference components preserves
both conditions.
\end{definition}

For example, suppose that a fixed number of students are randomly
selected for invitation within each stratum, independently across strata.
The invitation assignments within each stratum form a randomization block.
However, a stratum need not constitute an independent interference
component, since a student's exposure may depend on invitations assigned
to friends in different strata. Schools form independent interference
components if their invitation assignments are independent across schools,
exposures use only invitations within the same school, and invitations
have no effects on outcomes across schools. Throughout the paper,
\emph{component} is shorthand for an independent interference component
in Definition~\ref{jt:independent-components}.

\begin{remark}[Role of independent interference components]
\label{jt:role-components}
Under the response model and positive-variance conditions above, the
correction and its exact design-unbiasedness do not require multiple
independent interference components. These properties also hold in a
single connected network when reservations are fixed using the design
and pretreatment information and the local estimators satisfy the information
restrictions stated below. Independent interference components are, however,
required for the learning and aggregation procedure developed in
Section~\ref{jt:learning}. Pooled inference requires additional conditions,
given in Theorems~\ref{jt:stability} and~\ref{jt:transport}.
\end{remark}

Training data from components other than the one containing unit $i$ guide
the choice of $\mathcal V_i$, while the reserved blocks themselves remain
a subset of $\mathcal B_i$. We first condition on this training record,
which fixes the reservation. The information $\mathcal F_{-\mathcal V_i}$
then includes the training record and the unreserved assignments within
the component containing unit $i$. The reserved exposure variance is fixed
conditional on the training record, although it may differ across training
records that select different reservations.

Let $\widehat g_i$ and $\widehat\beta_i$ be any estimators of $g_i$ and
$\beta_i$, respectively, computed using only the information in
$\mathcal F_{-\mathcal V_i}$.
Subsection~\ref{jt:predictors} presents simple local averages and three
estimators that use a common center. We can learn this center from
independent training components or, for ridge and graph-based estimation,
specify it before treatment assignment. All four use only outcomes
unaffected by the reserved
assignments to estimate $g_i$ and $\beta_i$. We first
give the correction and its unbiasedness property for general estimators
to make clear which requirements are shared by all such choices. The
estimators, including any tuning used to construct them, must be
$\mathcal F_{-\mathcal V_i}$-measurable, and the score terms below must have
finite absolute expectations. Neither consistency nor unbiasedness of the
estimators, nor correct specification of a working model, is required for the
corrected score to be unbiased. Estimation accuracy instead affects
precision, as quantified in the next subsection. We form the corrected score
\begin{equation}
 \psi_i=\widehat\beta_i+
 q_i^V\{Y_i-\widehat g_i-t_i\widehat\beta_i\}.
 \label{jt:score}
\end{equation}
The residual uses $t_i=X_i-\mu_i$, where $\mu_i$ averages exposure over
all treatment assignments under the design. This centering matches the
response model $Y_i=g_i+\beta_it_i$: $\widehat g_i$ estimates the mean
outcome $g_i$ under the same full randomization design. The correction
weight $q_i^V=t_i^V/v_i^V$ uses $t_i^V=X_i-\mu_i^V$, where $\mu_i^V$
averages exposure over the reserved assignments with the unreserved
information held fixed. The first term in \eqref{jt:score} is an initial estimate of the exposure
slope; the second uses reserved randomization to correct its bias.
Theorem~\ref{jt:calibration} establishes that the corrected score is unbiased
even conditional on the information used to construct the local estimates.
We call this property \emph{exact calibration}.

Averaging the corrected scores gives the \emph{debiased ATTE estimator}
\[
 \widehat\tau_{\rm DB}
 =\frac1n\sum_{i=1}^n\psi_i
 =\frac1n\sum_{i=1}^n\widehat\beta_i
  +\frac1n\sum_{i=1}^n
      q_i^V\{Y_i-\widehat g_i-t_i\widehat\beta_i\}.
\]
The first term averages the estimated individual effects, while the second
uses the reserved randomization to remove their average bias under the
assumed response model.

For learning across components, let $(\mathcal J_c,I_c)_{c=1}^C$ satisfy
Definition~\ref{jt:independent-components}, with $N_c=|\mathcal J_c|$
intervention units and $n_c=|I_c|>0$ outcome units in component $c$,
where $N=\sum_{c=1}^C N_c$ and $n=\sum_{c=1}^C n_c$.
The numbers of intervention units and outcome units may vary across
components. For $i\in I_c$, we write $Y_i^{(z_{\mathcal J_c})}$ as
shorthand for $Y_i^{(z)}$, which is well defined by
Definition~\ref{jt:independent-components}. We define the component-specific
ATTE by
\[
 \begin{aligned}
 \tau_c
 &=\frac{1}{n_c}\sum_{i\in I_c}
   \left\{Y_i^{(\boldsymbol{1}_N)}-Y_i^{(\boldsymbol{0}_N)}\right\}\\
 &=\frac{1}{n_c}\sum_{i\in I_c}
   \left\{Y_i^{(\boldsymbol{1}_{N_c})}-Y_i^{(\boldsymbol{0}_{N_c})}\right\}\\
 &=\frac{1}{n_c}\sum_{i\in I_c}\beta_i.
 \end{aligned}
\]
\looseness=-1 The second equality follows because assignments outside component $c$
do not affect its outcomes, and the third follows from the linear
exposure-response model and the normalization of the exposure~weights.

Based on the component-specific ATTEs $\tau_1,\ldots,\tau_C$, we define
the equally weighted component \mbox{target as}
\[
 \tau_{\rm eq}=\frac1C\sum_{c=1}^C\tau_c.
\]
\begin{remark}[Choosing the causal target]
\label{jt:target-choice}
When components are schools, $\tau_{\rm eq}$ gives each school's ATTE
equal weight, regardless of the number of outcome units in that school.
By contrast, $\tau_n$ gives each outcome unit equal weight,
\[
 \tau_n=\sum_{c=1}^C\frac{n_c}{n}\tau_c,
 \qquad n=\sum_{c=1}^C n_c.
\]
The two targets coincide when component sizes are equal but can differ
otherwise. If the scientific question concerns the average effect on the
analyzed students, the researcher should choose $\tau_n$. If the question
concerns the average school-specific effect, with each school equally
represented, the researcher should prefer $\tau_{\rm eq}$. Independence
of the schools does not determine this scientific choice. We develop
methodology and analysis for both targets.
\end{remark}

To cover both choices, let $\omega_1,\ldots,\omega_C$ be fixed nonnegative
component weights with $\sum_c\omega_c=1$, and define
\[
 \tau_\omega=\sum_{c=1}^C\omega_c\tau_c.
\]
The choices $\omega_c=n_c/n$ and $\omega_c=1/C$ give $\tau_n$ and
$\tau_{\rm eq}$, respectively. These weights specify the causal target
and are distinct from the learned weights used to combine candidate
estimators within each component.

Partition the independent interference components into $K$ fixed, disjoint
subsets $F_1,\ldots,F_K$, called \emph{folds}, where $F_f$ contains the
indices of the components assigned to fold $f$. For example, when components
are schools, each fold contains a subset of the schools. When estimating
effects for components in $F_f$, data from components outside $F_f$ serve
as training data for choosing the reservation and estimation procedures and
the weights used to combine the resulting estimates.
Consider $M$ candidate estimators.
Each candidate specifies, for every outcome unit, which randomization
blocks to reserve and how to estimate its mean outcome and exposure slope
using the permitted information. A candidate may also average finitely many
such constructions with nonnegative weights summing to one, chosen without
using the evaluation fold. For $r=1,\ldots,M$, we define candidate $r$'s
estimator of the component-specific ATTE~$\tau_c$~as
\[
 s_{cr}=\frac{1}{n_c}\sum_{i\in I_c}\psi_{ir},
\]
where $\psi_{ir}$ is the corrected score in \eqref{jt:score} for outcome
unit $i$ under candidate $r$. If candidate $r$ combines several
constructions, $\psi_{ir}$ is the corresponding weighted average of their
corrected scores for unit~$i$. For an evaluation component
$c\in F_f$, candidate specifications and averaging weights are chosen
using records outside $F_f$. Within that component, each candidate
constructs its local estimates using the information permitted by its
reservations, as formalized below. These local estimators may differ
across both units and candidates.

\begin{samepage}
For each component $c$, all $M$ candidate estimators target the same
component-specific ATTE $\tau_c$. Depending on their variances and
covariances, a convex combination of these estimators may have smaller
variance than even the most precise individual candidate. Motivated by
this observation, we expand the class of estimators under consideration
to include all convex combinations of the candidate estimators. This class
contains each individual candidate as a special case. In
Section~\ref{jt:learning}, we develop a procedure for learning the
combination weights with the goal of improving the precision of the
overall estimator of $\tau_\omega$.
\par\end{samepage}

\begin{samepage}
For each evaluation fold $F_f$, let
$\widehat p_f=(\widehat p_{f,1},\ldots,\widehat p_{f,M})^\top$ denote
the weights used to combine the $M$ candidate estimators, where
$\widehat p_{f,r}\ge 0$ and $\sum_{r=1}^M\widehat p_{f,r}=1$.
For each component $c\in F_f$, the resulting estimator of $\tau_c$ is
\[
 \sum_{r=1}^M\widehat p_{f,r}s_{cr}.
\]
The subscript $f$ indicates that these weights are learned using records
outside the evaluation fold $F_f$.
\end{samepage}
The following theorem establishes exact design-unbiasedness for both
$\widehat\tau_{\rm DB}$ and the resulting component aggregation.

\begin{theorem}[Exact calibration with reserved randomization]
\label{jt:calibration}
Under \eqref{jt:schedule}, suppose the conditional variances in
\eqref{jt:reserved} are positive, the local estimators are
$\mathcal F_{-\mathcal V_i}$-measurable, and the score terms are integrable.
Then $\mathbb E(\psi_i\mid\mathcal F_{-\mathcal V_i})=\beta_i$.
Consequently, the debiased estimator satisfies
$\mathbb E_{\mathcal D}(\widehat\tau_{\rm DB})=\tau_n$.
More generally, any fixed weighted average of the scores is unbiased for
the corresponding weighted average of individual effects.

For the component construction above, suppose that the specifications of
the candidate estimators, including their reservations, and the combination
weights $\widehat p_f$ are measurable functions of records outside $F_f$.
For each $c\in F_f$ and $i\in I_c$, suppose that the local estimates entering
each corrected score are measurable with respect to those records and the
assignments within $c$ that are unreserved for that score. If each such
score satisfies the
positive-variance and integrability conditions above, then
\begin{equation}
 \widehat\tau_{H,\omega}=\sum_f\sum_{c\in F_f}\omega_c
                   \sum_r\widehat p_{f,r}s_{cr},\qquad
 \mathbb E\widehat\tau_{H,\omega}=\tau_\omega.
 \label{jt:honest}
\end{equation}
\end{theorem}

The subscript $H$ denotes \emph{honest learning}, meaning that we use
only data outside the evaluation fold to select the candidate specifications
and learn the combination weights. The second subscript identifies the
causal target. For the choices $\omega_c=1/C$ and $\omega_c=n_c/n$, we
denote the resulting estimators by $\widehat\tau_{H,\mathrm{eq}}$ and
$\widehat\tau_{H,n}$, which are unbiased for $\tau_{\rm eq}$ and $\tau_n$,
respectively.

The result permits unequal component sizes and data-dependent choices of
reservation and local estimation procedures, subject to the stated
information and integrability conditions. The local estimators need not
be consistent or unbiased.

Under the assumed linear exposure--response model, every valid
reservation yields an unbiased estimator of the same individual effect
$\beta_i$. Under nonlinear exposure--response relationships, the quantity
estimated by the corrected score may depend on the reservation.

The second part of the theorem shows how unbiasedness is preserved when
learning and combining candidate estimators. Consider schools that form
independent interference components. For a heldout school, schools outside
its fold can be used to choose the reservation and local estimation
procedures and the averaging weights for different candidate estimators.
Each candidate constructs its own estimates of mean outcomes and exposure
slopes using those training records and any local outcomes unaffected by
the assignments reserved for the unit being analyzed. Conditional on the training
information, every candidate remains unbiased for the heldout school's
ATTE. Because the learned weights sum to one, their weighted average is
also unbiased for that same effect. Averaging these estimates equally
across schools targets $\tau_{\rm eq}$, while weighting each school by
its fraction $n_c/n$ of analyzed students targets $\tau_n$.
Reusing the local estimates and combination weights preserves
exact design-unbiasedness for either target. To improve precision,
we learn the combination weights separately for each target because
$\omega_c$ enters the training criterion in
Subsection~\ref{jt:learning-weights-section}.

\begin{remark}[Full and partial reservation]
\label{jt:reservation-remark}
Full reservation sets $\mathcal V_i=\mathcal B_i$ and excludes from
local estimation every outcome affected by assignments in those
randomization blocks. Note that full reservation for unit $i$ does not
necessarily preclude local estimation. It reserves all randomization
blocks contributing to variation in $X_i$, while outcomes unaffected by
these blocks remain available for estimating $g_i$ and $\beta_i$.
Partial reservation uses a proper subset of
$\mathcal B_i$ and can retain additional outcomes. For example, suppose
$X_j=(Z_j+Z_{j+1})/2$ on a cycle of at least four units under independent
Bernoulli$(1/2)$ assignment, so each assignment forms a separate
randomization block. Under both full and partial reservation for unit $i$,
$Y_{i+2}$ remains available for local estimation because
$X_{i+2}=(Z_{i+2}+Z_{i+3})/2$ involves neither $Z_i$ nor $Z_{i+1}$.
Reserving only the block containing $Z_i$ permits use
of $Y_{i+1}$,
which depends on $Z_{i+1}$ and $Z_{i+2}$ but not on $Z_i$. Compared with
reserving both $Z_i$ and $Z_{i+1}$, the conditional exposure variance falls
from $1/8$ to $1/16$. Removing blocks from a given reservation
reduces the conditional exposure variance. For nonnested reservations,
the number of blocks alone need not determine which variance is larger.
Both choices in this example give unbiased scores,
but unbiasedness alone does not determine which yields a more precise
estimate. We return to this tradeoff in
Subsection~\ref{jt:reservation-risk-section}, which relates local estimation
error and reserved exposure variation to the risk of each corrected score.
Subsection~\ref{jt:separation-section} establishes strict precision gains
from partial reservation for specified local estimators.
\end{remark}

\Needspace{9\baselineskip}
\begin{remark}[Relationship to ERL]
\label{jt:erl-initialization}
For any valid reservation, we can write the corrected score in
\eqref{jt:score} as
\[
 \psi_i
 =\underbrace{q_iY_i}_{\text{ERL score}}
 +\underbrace{(q_i^V-q_i)Y_i}_{\text{Reservation adjustment}}
 +\underbrace{(1-q_i^Vt_i)\widehat\beta_i-q_i^V\widehat g_i}
             _{\text{Local estimation adjustment}}.
\]
The reservation adjustment replaces the unconditional exposure weight
$q_i$ with the conditional weight $q_i^V$. Under the conditions of
Theorem~\ref{jt:calibration}, both $q_iY_i$ and $q_i^VY_i$ have design
expectation $\beta_i$, so this adjustment has mean zero.
Its conditional mean given $\mathcal F_{-\mathcal V_i}$ can be nonzero.
The local estimation adjustment incorporates $\widehat g_i$ and
$\widehat\beta_i$ and has mean zero even conditional on
$\mathcal F_{-\mathcal V_i}$, including the training record when applicable.

Setting $\widehat g_i=\widehat\beta_i=0$ for every unit eliminates
the local estimation adjustment and gives
\[
 \widehat\tau_{\rm DB}=\frac1n\sum_{i=1}^n q_i^VY_i,
 \qquad
 \mathbb E\!\left(q_i^VY_i\mid\mathcal F_{-\mathcal V_i}\right)=\beta_i.
\]
This is a conditional version of ERL in which we center each exposure
at its conditional mean and divide the resulting deviation by its
conditional variance. Under full reservation, $q_i^V=q_i$, so the
reservation adjustment vanishes and we recover ERL exactly. Under
partial reservation, the two estimators generally differ.

For general local estimates, averaging the decomposition over units
gives $\widehat\tau_{\rm DB}$ as $\widehat\tau_{\rm ERL}$ plus two
mean-zero adjustments. Whether they improve precision depends on the variance of
their sum and its covariance with $\widehat\tau_{\rm ERL}$. The term
\emph{debiased} refers to correcting potential bias in the initial slope
estimates. ERL itself is already design-unbiased.

\end{remark}

\subsection{The Risk Of Reserving Less Randomization}
\label{jt:reservation-risk-section}
Removing blocks from a reservation can improve local estimation by
making additional outcomes available, but it reduces the exposure
variation available for correction.
The following result provides an exact decomposition of the conditional
mean squared error of the corrected score $\psi_i$. In this result, we
condition on the unreserved assignment record and, when learning from
independent interference components, the corresponding training data.
Averaging over this information then gives the unconditional risk.

\begin{proposition}[Conditional mean squared error of the corrected score]
\label{jt:reservation-risk}
Suppose the conditions of Theorem~\ref{jt:calibration} hold and the corrected
score $\psi_i$ is square integrable. Let $c_i^V=\mu_i^V-\mu_i$ denote
the shift from the unconditional mean exposure $\mu_i$ to the conditional
mean exposure $\mu_i^V$, so that $t_i=t_i^V+c_i^V$. Define
$m_{ki}^V=\mathbb E\{(t_i^V)^k\mid\mathcal F_{-\mathcal V_i}\}$,
$\delta_{gi}=g_i-\widehat g_i$, and
$\delta_{\beta i}=\beta_i-\widehat\beta_i$. Set
$e_i^V=\delta_{gi}+c_i^V\delta_{\beta i}$, the error in estimating the
conditional mean outcome $g_i+c_i^V\beta_i$ by
$\widehat g_i+c_i^V\widehat\beta_i$. Then the conditional mean squared
error of the corrected score $\psi_i$ admits the following decomposition.
\begin{equation}
 \mathbb E\{(\psi_i-\beta_i)^2\mid\mathcal F_{-\mathcal V_i}\}
 =\frac{(e_i^V)^2}{v_i^V}
 +\frac{2e_i^V\delta_{\beta i}m_{3i}^V}{(v_i^V)^2}
 +\delta_{\beta i}^2\left\{\frac{m_{4i}^V}{(v_i^V)^2}-1\right\}.
 \label{jt:risk-identity}
\end{equation}
\end{proposition}

Proposition~\ref{jt:reservation-risk} describes how much the corrected score
varies when the information used to construct the local estimators is held
fixed and only the reserved
assignments are rerandomized. Its conditional mean squared error is also its
conditional variance, because Theorem~\ref{jt:calibration} establishes
conditional unbiasedness. Averaging \eqref{jt:risk-identity} over the
unreserved assignments and any independent training data gives the
unconditional risk:
\[
\begin{aligned}
 \mathbb E\{(\psi_i-\beta_i)^2\}
 &=\operatorname{Var}(\psi_i)\\
 &=\mathbb E\!\left[
   \frac{(e_i^V)^2}{v_i^V}
   +\frac{2e_i^V\delta_{\beta i}m_{3i}^V}{(v_i^V)^2}
   +\delta_{\beta i}^2
      \left\{\frac{m_{4i}^V}{(v_i^V)^2}-1\right\}
   \right].
\end{aligned}
\]
The outer expectation accounts for the randomness of the local estimates
and any choices learned from independent training data, including the
reservation itself. By the law of total variance, the unconditional
variance of the corrected score equals the expectation of its conditional
variance plus the variance of its conditional mean. The latter is zero
because the conditional mean is always $\beta_i$. When the reservation is
selected using training data, the conditional exposure moments may also
depend on these data and therefore remain inside the expectation. Since
different reservations generally leave different sets of assignments
available for local estimation, we can compare their performance on a
common basis by considering the unconditional mean squared errors of the
resulting scores.

\Needspace{9\baselineskip}
To understand the three terms in \eqref{jt:risk-identity}, observe that
we can write the estimation error of the corrected score as
\[
 \psi_i-\beta_i
 =\underbrace{\frac{t_i^V}{v_i^V}e_i^V}_{\text{First component}}
 +\underbrace{\left\{\frac{(t_i^V)^2}{v_i^V}-1\right\}
              \delta_{\beta i}}_{\text{Second component}}.
\]
Both components have conditional mean zero given
$\mathcal F_{-\mathcal V_i}$. The first and third terms in
\eqref{jt:risk-identity} are their respective conditional variances,
and the second term is twice their conditional covariance.

\begin{itemize}
\item The first term, $(e_i^V)^2/v_i^V$, measures the contribution of
the error in estimating the conditional mean outcome. Recall that
$e_i^V=\delta_{gi}+c_i^V\delta_{\beta i}$, so this error can depend on
the accuracy of both local estimates. For a fixed nonzero estimation
error, reducing the reserved exposure variance increases this contribution.
Removing blocks from a reservation can change both the local estimates
and the conditional exposure shift $c_i^V$. When $v_i^V$ decreases,
the first term decreases only if the
proportional reduction in $(e_i^V)^2$ exceeds the proportional reduction
in $v_i^V$. For example, if the reserved exposure variance is halved, the
squared estimation error must decrease by more than half for this term to
decrease. The remaining two terms may also change, so an improvement in
this term alone does not guarantee an improvement in overall precision.

\item The second term, $2e_i^V\delta_{\beta i}m_{3i}^V/(v_i^V)^2$, equals
twice the conditional covariance between the two components of the
estimation error. It captures how errors in estimating the conditional
mean outcome and the exposure slope interact. Depending on its sign, this
term can amplify or offset the contributions of the first and third terms.
Its sign depends jointly on the signs of the two estimation errors and
the third conditional central moment of exposure, $m_{3i}^V$. In
particular, when the conditional exposure distribution is symmetric about
its mean, $m_{3i}^V=0$, and the two components are conditionally uncorrelated.

\item The third term measures the contribution of slope estimation error
through the second component of the corrected score's estimation error.
It can be written as
\[
 \delta_{\beta i}^2
 \operatorname{Var}\!\left(
  \frac{(t_i^V)^2}{v_i^V}\,\middle|\,\mathcal F_{-\mathcal V_i}
 \right).
\]
Thus, for a given slope estimation error, this contribution increases
with the variability of the squared standardized exposure deviation.
It vanishes if the slope estimate is exact or if the reserved assignments
always produce exposure deviations of the same magnitude. For example,
under independent Bernoulli$(1/2)$ assignment, suppose we reserve only
the assignment of intervention unit $j$ for outcome unit $i$. Then
$t_i^V=w_{ij}(Z_j-1/2)$, so the two possible exposure deviations have
equal magnitudes and opposite signs. Consequently, $(t_i^V)^2/v_i^V=1$
for either assignment, and the third term vanishes regardless of the
accuracy of the local slope estimate. Slope estimation error may
nevertheless affect the first term through $e_i^V$.
\end{itemize}

The preceding example illustrates how reserving a single assignment
can eliminate the third term in \eqref{jt:risk-identity}, even when the
local slope estimate is imperfect. We now consider more generally how
this term depends on the choice of reserved assignments. Under independent
Bernoulli assignment with treatment probability $1/2$, we can express
the coefficient of $\delta_{\beta i}^2$ in the third term of
\eqref{jt:risk-identity} in terms of each block's share of the reserved
exposure variance.

\Needspace{14\baselineskip}
\begin{corollary}[Concentration of reserved exposure variance]
\label{jt:variance-shares}
Suppose the conditions of Proposition~\ref{jt:reservation-risk} hold.
Let the intervention assignments be independent Bernoulli$(1/2)$
variables, each forming its own randomization block. Index these blocks
by the corresponding intervention units, so that $X_{ib}=w_{ib}Z_b$.
For each $b\in\mathcal V_i$, define
\[
 v_{ib}=\operatorname{Var}_{\mathcal D}(X_{ib})=\frac{w_{ib}^2}{4},
 \qquad
 v_i^V=\sum_{b\in\mathcal V_i}v_{ib},
 \qquad
 p_{ib}^V=\frac{v_{ib}}{v_i^V}.
\]
Then the conditional mean squared error of the corrected score satisfies
\[
 \mathbb E\!\left\{(\psi_i-\beta_i)^2\mid
             \mathcal F_{-\mathcal V_i}\right\}
 =\frac{(e_i^V)^2}{v_i^V}
  +2\left\{1-\sum_{b\in\mathcal V_i}(p_{ib}^V)^2\right\}
       \delta_{\beta i}^2.
\]
If the $k=|\mathcal V_i|$ reserved blocks contribute equally to the
reserved exposure variance, this expression reduces to
\[
 \mathbb E\!\left\{(\psi_i-\beta_i)^2\mid
             \mathcal F_{-\mathcal V_i}\right\}
 =\frac{(e_i^V)^2}{v_i^V}
  +2\left(1-\frac1k\right)\delta_{\beta i}^2.
\]
\end{corollary}

The shares $p_{ib}^V$ sum to one. The more concentrated the reserved
exposure variance is among a few blocks, the larger the sum of squared
shares and the smaller the coefficient of $\delta_{\beta i}^2$.
For example, this coefficient is zero for a single reserved block,
one for two equally contributing blocks, and $3/2$ for four equally
contributing blocks. If we reserve a smaller subset of the same equally
contributing blocks, this coefficient decreases while $1/v_i^V$ increases.
The choice of reservation can also change the local estimates and the shift $c_i^V$
in $e_i^V=\delta_{gi}+c_i^V\delta_{\beta i}$. Even when the coefficient
of $\delta_{\beta i}^2$ is zero, slope estimation error can still affect
the first term. Because the risk expressions involve unknown mean
outcomes and exposure slopes, we cannot use them directly to select
a reservation from the observed data.

The results in this subsection characterize the precision of individual
corrected scores. The precision of the debiased ATTE estimator also
depends on the covariances between these scores.
Subsection~\ref{jt:separation-section} accounts for these covariances
when comparing full and partial reservation with ERL.
Section~\ref{jt:learning} develops a procedure
for learning combinations of candidate estimators that accounts for
dependence among scores within interference components.

\subsection{Local Averaging And Regularized Estimation}
\label{jt:predictors}
We now address the practical question left open by
Theorem~\ref{jt:calibration} of how to construct the local estimates
$\widehat g_i$ and $\widehat\beta_i$ using only the permitted information.
We present four approaches. In each case, we insert the resulting
estimates into the corrected score
\eqref{jt:score} from Subsection~\ref{jt:reservation-construction},
\[
 \psi_i=\widehat\beta_i+q_i^V\{Y_i-\widehat g_i-t_i\widehat\beta_i\},
\]
subject to the information and integrability conditions stated there.
The relationship to ERL established in Remark~\ref{jt:erl-initialization}
applies to all four constructions.

As discussed in Remark~\ref{jt:role-components}, constructing the
corrected score does not require multiple independent interference
components. Even in a single connected network, we can estimate $g_i$
and $\beta_i$ using observations from outcome units whose exposures
and outcomes are unaffected by the assignments reserved for unit $i$.
When multiple independent interference components are available, we
can also use data from components outside the evaluation fold to obtain
shared initial estimates of mean outcomes and exposure slopes.

\Needspace{6\baselineskip}
For a fixed reservation $\mathcal V_i$ and an outcome unit $i\in I_c$,
let $\mathcal T_i$ denote the set of outcome units whose observations
we retain for local estimation of $g_i$ and $\beta_i$. We call
$\mathcal T_i$ the \emph{retained set} for unit $i$ and require that
\[
 \mathcal T_i\subseteq
 \left\{j\in I_c\mid\mathcal B_j\cap\mathcal V_i=\varnothing\right\}.
\]
In a single connected network, we take $C=1$ and $I_1=\{1,\ldots,n\}$.
\Needspace{4\baselineskip}
Recall that $\mathcal B_j$ contains the indices of the randomization
blocks that determine variation in $X_j$. The disjointness condition
ensures that, for~every~$j\in\mathcal T_i$, changing the assignments
reserved for unit $i$ while holding all other assignments fixed cannot
change $X_j$ or, under the response model, $Y_j$.
In particular, since $\varnothing\ne\mathcal V_i\subseteq\mathcal B_i$,
the retained set $\mathcal T_i$ excludes unit~$i$ itself.

Restricting $\mathcal T_i$ to outcome units in the same component as
unit $i$ is not necessary for exact design-unbiasedness. Indeed,
observations from other independent components are also unaffected by
the reserved assignments. We impose this restriction throughout the
paper to separate local estimation within components from learning
across components, as developed in Subsection~\ref{jt:learning-weights-section}.

We may retain all outcome units in $I_c$ satisfying the disjointness
condition or restrict attention to a subset whose observations are
expected to be particularly
informative for estimating $g_i$ and $\beta_i$. For example, we may
retain students with similar baseline characteristics or similar
nominated peers. We choose the retained set using only the known
network, the randomization design, and information recorded before
treatment assignment.

To illustrate the disjointness condition, suppose
\[
 X_i=\frac{Z_i+Z_{i+1}}2,
 \qquad
 X_{i+1}=\frac{Z_{i+1}+Z_{i+2}}2,
\]
with independent assignments, each forming its own randomization block.
If unit $i$ reserves only $Z_i$, we may include $i+1$ in $\mathcal T_i$
because $X_{i+1}$ depends only on $Z_{i+1}$ and $Z_{i+2}$. If unit $i$
reserves both $Z_i$ and $Z_{i+1}$, we must exclude $i+1$ from
$\mathcal T_i$ because $X_{i+1}$ depends on the reserved assignment
$Z_{i+1}$.

The simple local averages in Subsection~\ref{jt:local-averages} rely
only on the retained observations and can therefore be used both in a
single connected network and in experiments with multiple independent
interference components.
The center-only estimator in Subsection~\ref{jt:common-center} uses
only the independent training components to estimate $g_i$ and
$\beta_i$, even when $\mathcal T_i$ is nonempty. When independent
training components are available, the ridge and graph-based estimators
in Subsections~\ref{jt:ridge-estimation} and~\ref{jt:graph-estimation}
can use the retained observations, when available, to refine the
center learned from those components. Both methods can also start
from a prespecified center, whether the experiment has one connected
network or multiple independent components.

\subsubsection{Simple Local Averages}
\label{jt:local-averages}
When $\mathcal T_i$ is nonempty, define
\[
 \widehat g_i=\frac1{|\mathcal T_i|}\sum_{j\in\mathcal T_i}Y_j,
 \qquad
 \widehat\beta_i=\frac1{|\mathcal T_i|}\sum_{j\in\mathcal T_i}q_jY_j,
 \qquad q_j=\frac{t_j}{v_j}.
\]
The first average borrows information about mean outcomes; the second
borrows information about exposure slopes through exposure-weighted
outcomes. Under the response model, their expectations are the averages
of $g_j$ and $\beta_j$ over the retained units, which may differ from
$g_i$ and $\beta_i$. Both estimates nevertheless use only unreserved
information, so inserting them into \eqref{jt:score} gives an exactly
unbiased corrected score for $\beta_i$ by Theorem~\ref{jt:calibration}.
The exposure-weighted average here serves as an initial local slope
estimate; the causal-effect estimator is obtained by averaging the
corrected scores. If $\mathcal T_i$ is empty, setting
$\widehat g_i=\widehat\beta_i=0$ preserves unbiasedness. This choice
is also permissible when $\mathcal T_i$ is nonempty and, if adopted for
every outcome unit under full reservation, recovers ERL, as discussed
in Remark~\ref{jt:erl-initialization}.

\subsubsection{The Common Center and the Center-Only Estimator}
\label{jt:common-center}
When $\mathcal T_i$ is small, simple local averages can be sensitive
to individual observations. When $\mathcal T_i$ is empty, no retained
observations are available to estimate $g_i$ and $\beta_i$. In
experiments with multiple independent interference components, we can
address both situations by borrowing information across components.
For each evaluation fold $F_f$, we use data from components outside
$F_f$ to obtain initial estimates $\widehat a_f$ and
$\widehat b_f$ of the mean outcome and exposure slope, respectively.
We call $\widehat A_f=(\widehat a_f,\widehat b_f)^\top$ the
\emph{common center} for fold $F_f$ because all outcome units in that
fold share these starting values. The center can differ across folds,
and the underlying $g_i$ and $\beta_i$ may still vary across units.

We fit an unpenalized intercept and slope by weighted least squares,
\begin{equation}
 (\widehat a_f,\widehat b_f)
 \in\underset{(\alpha,\gamma)\in\mathbb R^2}{\arg\min}
 \sum_{c\notin F_f}\frac1{n_c}\sum_{j\in I_c}
                  (Y_j-\alpha-\gamma t_j)^2.
 \label{jt:center}
\end{equation}
Here $I_c$ is the set of outcome units in component $c$ and $n_c=|I_c|$.
The factor $1/n_c$ gives each training component equal total weight.
When all training components have the same size, the fit reduces to
ordinary least squares. If the centered exposures $t_j$ are identical
across all training observations, the regression cannot determine the
intercept and slope separately. In that case, we set $\widehat b_f=0$
and take $\widehat a_f$ to be the equally weighted average of the
training components' mean outcomes. This convention selects one
least-squares solution without assuming that the individual exposure
slopes are zero.

Conditional on the training record, the estimated common center
$\widehat A_f$ is fixed. When using a learned center in the remainder
of Subsection~\ref{jt:predictors}, we fix an evaluation fold $F_f$ and
write $A=(a,b)^\top$ for the realized value of $\widehat A_f$.

The \emph{center-only estimator} sets $\widehat g_i=a$ and
$\widehat\beta_i=b$ for every unit $i\in I_c$ with $c\in F_f$ and uses
full reservation, $\mathcal V_i=\mathcal B_i$. Since $q_i^V=q_i$ under
full reservation, its corrected score is
\[
 \psi_i=b+q_i\{Y_i-a-bt_i\}.
\]
We use full reservation for the center-only estimator because its
initial estimates come entirely from independent training components.
Reserving all blocks in $\mathcal B_i$ therefore leaves the information
used to estimate $g_i$ and $\beta_i$ unchanged. We could also use
partial reservation by replacing $q_i$ with $q_i^V$ in the score above.
Under the conditions of Theorem~\ref{jt:calibration}, this choice also
preserves exact design-unbiasedness. Although full reservation maximizes
the exposure variance available for correction, neither reservation
strategy uniformly dominates the other in precision, even for the
center-only estimator.

\Needspace{6\baselineskip}
\begin{example}[Full versus partial reservation for the center-only estimator]
\label{jt:example-center-only-precision}
Consider $C$ independent components partitioned into two fixed folds
of equal size. Each component has three outcome units and two pairs of
intervention units. Independently for each pair, we choose one member
uniformly at random for treatment. Each of the first two outcome units
places weight $2/3$ on the first member of pair one and weight $1/3$
on the first member of pair two. The third unit places the same weights
on the second members of the two pairs.

Within each fold $F_f$, $f=1,2$, suppose that all outcome units share
a mean outcome $g^{(f)}$ and an exposure slope $\beta^{(f)}$. Write $\Delta_g=g^{(1)}-g^{(2)}$ and
$\Delta_\beta=\beta^{(1)}-\beta^{(2)}$ for the differences between folds.
For either evaluation fold, the regression in \eqref{jt:center} recovers
the mean outcome and exposure slope of the training fold exactly for
every assignment allowed by the design.

Let $\widehat\tau_{\rm full}$ and $\widehat\tau_{\rm partial}$ denote
the averages of the center-only scores over all outcome units when we
reserve both pairs and only the first pair, respectively. Both estimators
are unbiased for $\tau_{\rm eq}=\tau_n=(\beta^{(1)}+\beta^{(2)})/2$.
Their exact variances are
\[
 \operatorname{Var}(\widehat\tau_{\rm full})
 =\frac1C\left(\frac45\Delta_g^2+\frac{16}{25}\Delta_\beta^2\right),
 \qquad
 \operatorname{Var}(\widehat\tau_{\rm partial})
 =\frac1C\left(\Delta_g^2+\frac14\Delta_\beta^2\right).
\]
In this design, full reservation is more precise when the folds differ
only in mean outcome ($\Delta_g\ne0$, $\Delta_\beta=0$), whereas partial
reservation is more precise when they differ only in exposure slope
($\Delta_g=0$, $\Delta_\beta\ne0$). If the folds agree on both
parameters, each estimator recovers the target exactly. Since every
exposure depends on the first pair, $\mathcal T_i$ is empty under both
rules. The difference in precision therefore comes entirely from the
choice of correction weight.
\end{example}

\Needspace{5\baselineskip}
\noindent\textbf{Refining the common center.}
We next consider two estimators of $(g_i,\beta_i)$. The ridge estimator
in Subsection~\ref{jt:ridge-estimation} and the graph-based estimator
in Subsection~\ref{jt:graph-estimation} can both be expressed as
adjustments to the common center based on the residual outcomes
$R_j=Y_j-a-bt_j$ for $j\in\mathcal T_i$. Under the response model,
$R_j=(g_j-a)+(\beta_j-b)t_j$. In vector form, the retained residuals are
\[
 R_{\mathcal T_i}=Y_{\mathcal T_i}-a\boldsymbol1-bt_{\mathcal T_i},
\]
where $Y_{\mathcal T_i}$ and $t_{\mathcal T_i}$ are the outcome and
centered exposure vectors restricted to $\mathcal T_i$, and
$\boldsymbol1$ is a vector of ones of the required dimension.
For each unit $i$, ridge estimation fits a single line to the retained
observations and penalizes departures of its intercept and slope from
$a$ and $b$, respectively. Graph-based estimation allows these
departures to vary across units and uses similarities among units to
relate them.

We can use both methods in a single connected network by specifying
$A=(a,b)^\top$ before treatment assignment using only the design and
pretreatment information. For example, setting $a=b=0$ gives $R_j=Y_j$
for each $j\in\mathcal T_i$, so $R_{\mathcal T_i}=Y_{\mathcal T_i}$.
In this setting, the retained observations supply all the outcome data
for the local fit. Both methods yield exactly design-unbiased corrected
scores under the conditions of Theorem~\ref{jt:calibration}, including
the information restrictions on any tuning parameters. The learning and
aggregation procedure in Section~\ref{jt:learning} still requires
multiple independent interference components.

\Needspace{10\baselineskip}
\subsubsection{Ridge Estimation}
\label{jt:ridge-estimation}
For each outcome unit $i$, we fit a separate ridge regression of $Y_j$
on $t_j$ using the observations indexed by $j\in\mathcal T_i$. If the
retained units have mean outcomes and exposure slopes similar to those
of unit $i$, the fitted intercept and slope can provide useful estimates
of $g_i$ and $\beta_i$. For fixed penalty parameters
$\lambda_g>0$ and $\lambda_\beta>0$, we define
\[
 (\widehat g_i,\widehat\beta_i)
 =\underset{(\alpha,\gamma)\in\mathbb R^2}{\arg\min}
 \left\{
  \sum_{j\in\mathcal T_i}(Y_j-\alpha-\gamma t_j)^2
  +\lambda_g(\alpha-a)^2+\lambda_\beta(\gamma-b)^2
 \right\}.
\]
Here $\alpha$ and $\gamma$ are the candidate intercept and slope.
Conventional ridge regression typically leaves the intercept unpenalized.
As Proposition~\ref{jt:reservation-risk} shows, errors in estimating
either $g_i$ or $\beta_i$ can affect the precision of the corrected
score. We therefore penalize departures of both coefficients from the
common center $(a,b)$. When we learn the center from independent training
components, shrinking the intercept toward $a$ and the slope toward $b$
allows us to borrow information about both the mean outcome and the
exposure slope. For $a=b=0$, the penalty reduces to
$\lambda_g\alpha^2+\lambda_\beta\gamma^2$.

Separate penalties allow us to account for differences in how well
$a$ and $b$ represent $g_i$ and $\beta_i$, respectively. For example,
if mean outcomes are similar across units but exposure slopes vary
substantially, we may wish to shrink the intercept more strongly toward
$a$ by increasing $\lambda_g$ while holding $\lambda_\beta$ fixed.
In the equal-penalty special case
$\lambda_g=\lambda_\beta=\lambda_{\mathrm{ridge}}$, the two squared
departures receive equal weight. The regressors can differ in scale, so
equal weights need not produce equal shrinkage.

\Needspace{5\baselineskip}
If $\mathcal T_i$ is nonempty, a positive slope penalty
$\lambda_\beta$ alone suffices for a unique solution, even with a single
retained observation or identical retained centered exposures.
To see why, suppose all retained centered exposures equal $t^*$.
The least-squares term determines $\alpha+\gamma t^*$ uniquely as
the mean retained outcome, while the slope penalty uniquely
determines $\gamma=b$, thereby also determining the intercept.
If $\mathcal T_i$ is empty, setting $\lambda_g=0$ and
$\lambda_\beta>0$ fixes $\gamma=b$ but leaves the intercept undetermined. With both penalties positive,
the unique solution in this case is
$(\widehat g_i,\widehat\beta_i)=(a,b)$.

\Needspace{6\baselineskip}
Let $H_i$ be the $|\mathcal T_i|\times 2$ matrix with rows $(1,t_j)$
in the same order as the entries of $Y_{\mathcal T_i}$, and let
$\Lambda=\operatorname{diag}(\lambda_g,\lambda_\beta)$. With
$A=(a,b)^\top$, the solution can be written in two equivalent forms,
\[
 \begin{aligned}
 \begin{pmatrix}\widehat g_i\\ \widehat\beta_i\end{pmatrix}
 &=(H_i^\top H_i+\Lambda)^{-1}
   (H_i^\top Y_{\mathcal T_i}+\Lambda A)\\
 &=A+(H_i^\top H_i+\Lambda)^{-1}
      H_i^\top R_{\mathcal T_i}.
 \end{aligned}
\]
The second expression shows how the retained residuals
$R_{\mathcal T_i}=Y_{\mathcal T_i}-H_iA$ adjust the common center.

\Needspace{7\baselineskip}
\begin{remark}[Ordinary least squares and simple local averages]
\label{jt:ols-local-averages}
Setting $\lambda_g=\lambda_\beta=0$ reduces the ridge criterion to
ordinary least squares (OLS). The resulting estimates generally differ
from the simple local averages in Subsection~\ref{jt:local-averages}.
To compare them, fix a nonempty retained set $\mathcal T_i$ and let
$m=|\mathcal T_i|$. With all sums in this remark taken over
$j\in\mathcal T_i$, define
\[
 \bar t=\frac1m\sum_j t_j,\qquad
 \bar Y=\frac1m\sum_j Y_j,\qquad
 s_t^2=\frac1m\sum_j(t_j-\bar t)^2.
\]
When $s_t^2>0$, we can write the two pairs of estimates as
\[
 \begin{aligned}
 \widehat g_i^{\mathrm{avg}}&=\bar Y,
 &\qquad \widehat\beta_i^{\mathrm{avg}}
   &=\frac1m\sum_j\frac{t_j}{v_j}Y_j,\\[4pt]
 \widehat g_i^{\mathrm{OLS}}&=\bar Y-\bar t\,\widehat\beta_i^{\mathrm{OLS}},
 &\qquad \widehat\beta_i^{\mathrm{OLS}}
   &=\frac1m\sum_j\frac{t_j-\bar t}{s_t^2}Y_j.
 \end{aligned}
\]
The two methods use different moments to determine the weight on
$Y_j$ in the slope estimate. The simple local average uses the known
design mean $0$ and variance $v_j$ of $t_j$, allowing $v_j$ to vary
across units. OLS uses the empirical mean $\bar t$ and variance
$s_t^2$ computed across the retained units.

For fixed centered exposures with $s_t^2>0$, the two pairs of estimates
coincide for every outcome vector $Y_{\mathcal T_i}$ if and only if
\[
 \bar t=0
 \qquad\text{and}\qquad
 v_j=s_t^2\quad\text{for every }j\in\mathcal T_i\text{ with }t_j\ne0.
\]
When $\bar t=0$ and $t_j=0$, the outcome $Y_j$ has zero weight in both
slope estimates, regardless of $v_j$.

If $s_t^2=0$, all retained centered exposures are identical. The
simple local averages remain well defined, whereas OLS cannot
determine the intercept and slope separately.
\end{remark}

\subsubsection{Graph-Based Estimation}
\label{jt:graph-estimation}
We use two similarity graphs on the same set of outcome units.
In the first graph, we assign a larger weight $(S_g)_{ik}$ to
units $i$ and $k$ when we expect their mean outcomes $g_i$ and
$g_k$ to be more similar. In the second, we choose $(S_\beta)_{ik}$
according to the expected similarity of their exposure slopes
$\beta_i$ and $\beta_k$. The two graphs may differ in both their
links and their weights. For $s\in\{g,\beta\}$, we take $S_s$ to be
fixed, symmetric, and entrywise nonnegative. We set $(S_s)_{ii}=0$
by convention because the diagonal entries cancel in the graph
Laplacian defined below.

For example, students who nominate several of the same peers may
share a social environment and thus have similar mean outcomes.
One way to capture this overlap is to set
\[
 (S_g)_{ik}=\sum_j w_{ij}w_{kj},\qquad i\ne k.
\]
If we expect students who share peers to respond similarly to changes
in treatment exposure, we can also use $S_\beta=S_g$. Alternatively,
we might expect students with similar positions in the friendship
network to be similarly susceptible to peer influence, even if they
nominate different peers. We could then assign larger weights in $S_\beta$ to pairs of students
who received similar numbers of nominations before treatment.

The exposure matrix $W$ determines how assignments translate into
exposures. The matrices $S_g$ and $S_\beta$ guide estimation.
Sharing intervention neighbors alone implies neither similar mean
outcomes nor similar exposure slopes. Under the conditions of
Theorem~\ref{jt:calibration}, the choice of similarity graphs can
affect precision without compromising exact design-unbiasedness.

\citet{li2019network} use a graph Laplacian penalty in regression
with network-linked data, and \citet{kirichenko2017} use Laplacian-based
priors to estimate smooth functions on graphs.
For each $s\in\{g,\beta\}$, we use the graph Laplacian
$L_{0,s}=\operatorname{diag}(S_s\boldsymbol1)-S_s$ to penalize
differences between linked units. For any vector $x$ indexed by the
outcome units,
\[
 x^\top L_{0,s}x=\frac12\sum_{k,\ell}(S_s)_{k\ell}(x_k-x_\ell)^2.
\]
A larger weight $(S_s)_{k\ell}$ imposes a heavier penalty on the difference $x_k-x_\ell$.

We normalize each Laplacian separately. If $L_{0,s}\ne0$, we obtain
$L_s$ by dividing $L_{0,s}$ by its mean diagonal, which is the average
weighted degree of the corresponding graph. Otherwise, we set $L_s=0$.
This normalization
makes $L_s$ invariant to multiplying all entries of $S_s$ by the
same positive constant. It also gives $L_s$ and the identity matrix
$I$ the same mean diagonal whenever the graph has links.

\Needspace{6\baselineskip}
For smoothing parameters $\rho_g,\rho_\beta\in[0,1)$, define
\[
 Q_g=(1-\rho_g)I+\rho_g L_g,\qquad
 Q_\beta=(1-\rho_\beta)I+\rho_\beta L_\beta.
\]
For $s\in\{g,\beta\}$, the quadratic form
\[
 x^\top Q_s x=(1-\rho_s)\sum_k x_k^2+\rho_s x^\top L_s x
\]
assigns weight $1-\rho_s$ to squared departures from zero and weight
$\rho_s$ to squared differences between linked units in the
corresponding graph. Each $L_s$ is singular because
$L_s\boldsymbol1=\boldsymbol0$. Requiring $\rho_s<1$ gives the first
term positive weight and makes $Q_s$ positive definite.

\Needspace{9\baselineskip}
\noindent\textbf{Joint estimation of mean outcomes and exposure slopes.}
For each outcome unit $i$, the ridge estimator in
Subsection~\ref{jt:ridge-estimation} fits a single line to the retained
observations. We now allow each outcome unit $k$ to have its own
intercept $a+h_k$ and slope $b+d_k$. The vectors $h$ and $d$ represent
candidate departures of the mean outcomes and exposure slopes from
the common center $(a,b)$. Both vectors have a coordinate for every
outcome unit, including $i$. When using independent interference
components, we construct both graphs and fit both vectors within the
component containing~$i$.

Let $\lambda_{\mathrm{graph},g},\lambda_{\mathrm{graph},\beta}>0$.
For a fixed outcome unit $i$, we suppress the dependence of the
fitted vectors on $i$ and define
\[
 \begin{aligned}
 (\widehat h,\widehat d)
 =\underset{h,d}{\arg\min}\ \biggl\{&
 \sum_{j\in\mathcal T_i}(R_j-h_j-t_jd_j)^2\\
 &+\lambda_{\mathrm{graph},g}\,h^\top Q_g h
   +\lambda_{\mathrm{graph},\beta}\,d^\top Q_\beta d\biggr\},
 \end{aligned}
\]
where $R_j=Y_j-a-bt_j$. The $i$th coordinates of the two fitted
vectors give the estimates for unit~$i$
\[
 \widehat g_i=a+\widehat h_i,\qquad
 \widehat\beta_i=b+\widehat d_i.
\]
We repeat this procedure for each outcome unit using its
corresponding retained set.

For $s\in\{g,\beta\}$, the coefficient
$\lambda_{\mathrm{graph},s}$ controls the overall strength of the
corresponding penalty. Within that penalty,
the ratio of the weight on differences between linked units to the
weight on departures from the common center is $\rho_s/(1-\rho_s)$.
Changing $\lambda_{\mathrm{graph},s}$ scales both weights together
and leaves this ratio unchanged. Even if $S_g=S_\beta$, we might
choose $\rho_g>\rho_\beta$ when we expect the links to be more
informative about mean outcomes than about exposure slopes.

Although
$i\notin\mathcal T_i$, the penalties on differences between linked
units allow the retained observations to inform the estimates for
unit~$i$ through paths in the respective graphs. For example,
suppose that the similarity graph for mean outcomes contains the path
$i\text{--}k\text{--}j$, where $j\in\mathcal T_i$ and $k\notin\mathcal T_i$.
When $\rho_g>0$, the penalties on $(h_i-h_k)^2$ and $(h_k-h_j)^2$
allow the observed outcome of unit $j$ to inform the estimation of
$g_i$ through the fitted value of $h_k$, without using the observed
outcome of unit~$k$.

\Needspace{4\baselineskip}
If $\rho_g=0$, then $Q_g=I$. Since $i\notin\mathcal T_i$,
the only term in the objective involving $h_i$ is
$\lambda_{\mathrm{graph},g}h_i^2$. Consequently, $\widehat h_i=0$
and $\widehat g_i=a$, regardless of $\rho_\beta$. By the same
argument, if $\rho_\beta=0$, then $\widehat\beta_i=b$, regardless
of $\rho_g$.

Since $Q_g$ and $Q_\beta$ are positive definite and
both penalty coefficients are positive, the criterion is strictly
convex and has a unique minimizer. In the ridge fit of
Subsection~\ref{jt:ridge-estimation}, a positive slope penalty alone
suffices for uniqueness when $\mathcal T_i$ is nonempty. The graph-based
fit requires both penalty coefficients to be positive even in this case.
Since $i\notin\mathcal T_i$, setting $\lambda_{\mathrm{graph},g}=0$
would remove $h_i$ from the objective entirely, and setting
$\lambda_{\mathrm{graph},\beta}=0$ would likewise remove $d_i$.
If $\mathcal T_i$ is empty, both fitted vectors are zero and the
estimates equal $(a,b)$.

\Needspace{8\baselineskip}
\noindent\textbf{Closed-form estimates.}
For a nonempty retained set, we can compute the estimates for unit~$i$
directly without explicitly computing the remaining coordinates of the
fitted vectors $\widehat h$ and $\widehat d$. Define
\[
 G_g=\frac{Q_g^{-1}}{\lambda_{\mathrm{graph},g}},
 \qquad
 G_\beta=\frac{Q_\beta^{-1}}{\lambda_{\mathrm{graph},\beta}}.
\]
The inverses of $Q_g$ and $Q_\beta$ are defined on their respective
full graphs and can be reused across outcome units for a given pair
of similarity graphs and fixed tuning parameters. Let $D_i$ be the diagonal matrix with entries $t_j$,
$j\in\mathcal T_i$, in the order used for $R_{\mathcal T_i}$, and set
\[
 M_i=I+G_g[\mathcal T_i,\mathcal T_i]
           +D_iG_\beta[\mathcal T_i,\mathcal T_i]D_i.
\]
Solving the first-order optimality conditions of the joint penalized
least-squares problem gives the following closed-form estimates for
unit~$i$.
\begin{equation}
 \widehat g_i=a+G_g[i,\mathcal T_i]M_i^{-1}R_{\mathcal T_i},
 \qquad
 \widehat\beta_i=b+G_\beta[i,\mathcal T_i]D_iM_i^{-1}R_{\mathcal T_i}.
 \label{jt:graph}
\end{equation}

\begin{remark}[Extension to general positive semidefinite matrices]
\label{jt:graph-psd}
More generally, we can use \eqref{jt:graph} with any symmetric
positive semidefinite matrices $G_g$ and $G_\beta$. The identity
term keeps $M_i$ positive definite even when either matrix is singular.
Thus, \eqref{jt:graph} also accommodates matrices that cannot be
obtained from the Laplacian penalties above. Under the conditions of
Theorem~\ref{jt:calibration}, including the information restrictions
on the choice of matrices and tuning parameters, the corrected score
remains exactly design-unbiased regardless of how well the chosen
matrices describe similarities among outcome units.
\end{remark}

\subsubsection{Choosing Between a Zero and a Learned Center}
\label{jt:choice-of-center}
For ridge and graph-based estimation, we can use either the zero center
$(0,0)^\top$ or the center $\widehat A_f$ learned from components
outside the evaluation fold~$F_f$.
Neither choice of center yields a uniformly more precise estimator.

We expect borrowing to help when the training components yield reliable
estimates of the mean outcomes and exposure slopes typical of the
evaluation components. The potential gain is particularly large when
these quantities differ appreciably from zero, since the zero center
then provides a poor approximation to them.
Borrowing can
hurt when the fitted center is noisy or the training and evaluation
components differ systematically.

\Needspace{9\baselineskip}
\begin{example}[Precision gains and losses from borrowing across components]
\label{jt:example-borrowing-precision}
Consider $C$ independent components divided into two fixed folds.
Each component contains one outcome unit and one intervention unit,
with $X_i=Z_i$ and independent Bernoulli$(1/2)$ assignments.
All exposure slopes are zero. We use full reservation and average
the corrected scores equally across components. Since each retained
set is empty, both ridge and graph-based estimation with positive
penalties return the chosen center.

If every outcome equals one, \eqref{jt:center} gives $(1,0)^\top$ in
both folds. The ATTE estimator has variance $4/C$ with the zero
center and zero variance with the learned center. If instead outcomes
equal one in the first fold and minus one in the second, each fold
learns the opposite intercept. Using the learned center then doubles
each corrected score and increases the variance of the ATTE estimator
from $4/C$ to $16/C$.
\end{example}

\subsection{Precision Gains from Partial Reservation}
\label{jt:separation-section}
Moving from full to partial reservation can make additional outcomes
available for local estimation, but it reduces the exposure variation
available for correction.
We identify conditions under which partial reservation yields a more
precise ATTE estimator than full reservation and both improve on ERL.

We consider general bipartite networks and average the corrected
scores obtained by reserving one intervention neighbor's assignment
at a time. This is a special case of the construction in
Subsection~\ref{jt:reservation-construction}, which allows a candidate
to combine scores of the form \eqref{jt:score} across reservations
for the same outcome unit. We show when the variance ordering holds
for sufficiently large ridge penalties and establish a sharp upper
bound on the ratio of the intercept penalty to the slope penalty.

Throughout this subsection, the intervention assignments are independent,
and each forms its own randomization block. Let $Z_u$ have a
Bernoulli$(\pi_u)$ distribution, with $0<\pi_u<1$, and write
$r_u=\pi_u(1-\pi_u)$ for its variance. We index blocks by intervention
units and write $\mathcal B_i=\{u:w_{iu}>0\}$. Under independence, the
exposure variance simplifies to
\[
 v_i=\sum_{u\in\mathcal B_i} w_{iu}^2 r_u.
\]

For unit $i\in I_c$, full reservation sets aside all assignments in
$\mathcal B_i$. Under partial reservation, we reserve $Z_u$ alone
and estimate $g_i$ and $\beta_i$ separately for each $u\in\mathcal B_i$.
Retaining all eligible outcomes in the same component gives
\[
 \mathcal T_i^F=\{j\in I_c:\mathcal B_j\cap\mathcal B_i=\varnothing\},
 \qquad
 \mathcal T_{iu}^P=\{j\in I_c:u\notin\mathcal B_j\}.
\]
Let $(\widehat g_i^F,\widehat\beta_i^F)$ and
$(\widehat g_{iu}^P,\widehat\beta_{iu}^P)$ denote the respective local
estimates. The corrected scores in \eqref{jt:score} are
\[
 \begin{aligned}
 \psi_i^F
 &=\widehat\beta_i^F+
 q_i\{Y_i-\widehat g_i^F-t_i\widehat\beta_i^F\},\\
 \psi_{iu}^P
 &=\widehat\beta_{iu}^P+
 q_{iu}\{Y_i-\widehat g_{iu}^P-t_i\widehat\beta_{iu}^P\}.
 \end{aligned}
\]
Here $q_i=t_i/v_i$. When only $Z_u$ is reserved, independence gives
$q_{iu}=(Z_u-\pi_u)/(w_{iu}r_u)$ because only $w_{iu}Z_u$ varies
conditional on the other assignments.

Applying Theorem~\ref{jt:calibration} separately to each reservation
$\mathcal V_i=\{u\}$ gives $\mathbb E_{\mathcal D}(\psi_{iu}^P)=\beta_i$
for every $u\in\mathcal B_i$. By linearity of expectation, any fixed
convex combination of these scores is design-unbiased for $\beta_i$.

We choose the averaging weights $p_{iu}$ so that $Y_i$ has the same
coefficient in the averaged score as in the full-reservation score.
That is, we require $\sum_{u\in\mathcal B_i}p_{iu}q_{iu}=q_i$ for every
treatment assignment. This gives each score $\psi_{iu}^P$ a weight
proportional to $\operatorname{Var}(w_{iu}Z_u)=w_{iu}^2r_u$, the
contribution of $Z_u$ to the exposure variance $v_i$.
Specifically, we define
\[
 p_{iu}=\frac{w_{iu}^2r_u}{v_i},\qquad
 \psi_i^P=\sum_{u\in\mathcal B_i}p_{iu}\psi_{iu}^P,\qquad
 \widehat\tau_D=\frac1n\sum_{i=1}^n\psi_i^D,\quad D\in\{F,P\}.
\]

With these weights, using the full-reservation estimates for every $u$
would give $\psi_i^P=\psi_i^F$ for every assignment.

For both rules, we use the ridge regression of
Subsection~\ref{jt:ridge-estimation}. Before randomization, we fix a
common center $(a,b)$ and positive penalties $\lambda_g$ and
$\lambda_\beta$ for all fits. If the retained set is empty, the fitted
intercept and slope equal $a$ and $b$, respectively. Write
$\gamma=\lambda_g/\lambda_\beta$ for the penalty ratio. As both penalties increase, the local estimates
shrink toward $(a,b)$, so both estimators converge to the center-only
estimator of Subsection~\ref{jt:common-center},
\[
 \widehat\tau_{\rm CO}
 =b+\frac1n\sum_{i=1}^n q_i(Y_i-a-bt_i).
\]

\Needspace{18\baselineskip}
\begin{theorem}[Precision gains in a general bipartite network]
\label{jt:general-precision}
For every fixed center $(a,b)$ and every fixed pair of positive
penalties, $\widehat\tau_F$, $\widehat\tau_P$, and
$\widehat\tau_{\rm CO}$ are exactly design-unbiased for $\tau_n$.
Let $\kappa=\max\{0,\max_{1\le u\le N}(2\pi_u-1)\}$ and
$\gamma_\star=\min_{0\le c<1}\frac{2(3-c^2)}{(1-c^2)(3+2c)}
\approx 1.77247$.
For each fixed network, assignment design, response array, and
center, there exists a finite threshold $\lambda_\star$ such that
under the following conditions,
\begin{itemize}[leftmargin=*,itemsep=0.25\baselineskip,parsep=0pt,topsep=0.25\baselineskip]
\item One pair of outcome units has
disjoint sets of intervention neighbors, and another pair has
overlapping but unequal sets. The units in each pair belong to the
same component, although the two pairs may come from different
components,
\item For every outcome
unit $i$, $0\le b\le\beta_i$ and $0\le a-\kappa b<g_i-\kappa\beta_i$,
\item The penalties satisfy
$\lambda_g>\lambda_\star$ and $0<\gamma=\lambda_g/\lambda_\beta\le\gamma_\star$,
\end{itemize}
the variance ordering below holds
\[
 \operatorname{Var}(\widehat\tau_P)
 <\operatorname{Var}(\widehat\tau_F)
 <\operatorname{Var}(\widehat\tau_{\rm CO})
 \le\operatorname{Var}(\widehat\tau_{\rm ERL}).
\]
If all $\pi_u\le 1/2$, the same conclusion holds with
$\gamma_\star$ replaced by any finite upper bound $\Gamma>0$,
where $\lambda_\star$ may depend on $\Gamma$.
\end{theorem}

The pair with disjoint neighbor sets ensures that at least one outcome
is available for local estimation under full reservation. The pair
with overlapping but unequal sets ensures that at least one partial
reservation makes an additional outcome available. We can view the
move from the center-only estimator to full reservation and then to
averaged partial reservation as two successive adjustments. Under the
conditions of Theorem~\ref{jt:general-precision}, the leading term of
each adjustment we subtract has positive covariance with the center-only
estimator. For sufficiently large penalties, the resulting variance
reductions outweigh the variability introduced by the adjustments.

\Needspace{5\baselineskip}
\begin{remark}[Role of the common center]
\label{jt:precision-center}
At $(a,b)=(0,0)$, the center-only estimator equals ERL and the response
conditions reduce to $\beta_i\ge0$ and $g_i>\kappa\beta_i$.
Under the stated network and penalty conditions, the first two variance
inequalities in Theorem~\ref{jt:general-precision} continue to hold
whenever the residual outcomes
$R_i=Y_i-a-bt_i$ satisfy $\beta_i-b\ge0$ and
$g_i-a>\kappa(\beta_i-b)$ for every $i$. The additional restrictions
$b\ge0$ and $a\ge\kappa b$ ensure that the center-only estimator is
at least as precise as ERL, with equality only at the zero center.
\end{remark}

\Needspace{5\baselineskip}
\begin{remark}[Sharpness of the penalty ratio bound]
\label{jt:precision-ratio}
The bound $\gamma_\star$ is sharp over the class in
Theorem~\ref{jt:general-precision}. For every fixed $\gamma>\gamma_\star$,
even with $(a,b)=(0,0)$, we can choose a network, assignment design,
and response parameters satisfying the other assumptions such that
full reservation has higher variance than ERL for all sufficiently
large $\lambda_g$. When all treatment probabilities equal a common
$\pi>1/2$, the sharp upper bound increases to $1/\{2\pi(1-\pi)\}$.
\end{remark}

The threshold $\lambda_\star$ depends on unknown response parameters.
As the penalties increase at a fixed ratio, the first two variance
gaps in Theorem~\ref{jt:general-precision} vanish. At smaller penalties,
both comparisons can reverse. A gain from averaging over reservations
does not imply a gain for every single reservation.

\section{Aggregation Across Independent Interference Components}
\label{jt:learning}

We now describe how to learn and combine the estimators from
Section~\ref{jt:method} across independent interference components and
quantify uncertainty for the weighted target $\tau_\omega$ defined in
Subsection~\ref{jt:reservation-construction}.
Subsection~\ref{jt:learning-weights-section} explains how we use data
from components outside each evaluation fold to learn a common center
and weights for combining the candidate estimators.
Subsection~\ref{jt:stability-section} bounds the excess training risk
of the learned combination and establishes conditions under which we
can use variation across component estimates to construct
asymptotically valid confidence intervals despite the dependence
introduced by shared training data. Finally,
Subsection~\ref{jt:transport-section} gives conditions under which the
training data reliably indicate how the choice of combination weights
affects the precision of the final estimator. Under these
conditions and with vanishing penalties and optimization gaps, the
learned combination is
asymptotically optimal in mean squared error among fixed convex
combinations of the specified candidates that use the same weights
in every fold.

\subsection{Learning Common Centers And Candidate Weights}
\label{jt:learning-weights-section}
Consider a \emph{dictionary} of $M\ge1$ candidate estimators indexed by
$r=1,\ldots,M$. Each candidate may use any of the local estimation
procedures in Subsection~\ref{jt:predictors} or combine the resulting
corrected scores using prespecified convex weights, as described in
Subsection~\ref{jt:reservation-construction}. Candidates may differ in
their reservation and retained-set rules, local estimation procedures,
tuning parameters, similarity matrices, and use of the common center.
We call a candidate \emph{calibrated} if each of its constituent
corrected scores satisfies the exact calibration property established
in Theorem~\ref{jt:calibration}.
Each result below applies to any dictionary of calibrated candidates
that satisfies its assumptions.

Each candidate specifies a procedure that we apply to every component,
even when the networks differ. For example, under the design in
Subsection~\ref{jt:separation-section}, one candidate uses full
reservation, setting aside the assignments of all intervention
neighbors of each outcome unit. Another reserves one neighbor's
assignment at a time and takes a weighted average of the resulting
corrected scores. In both cases, the reservation rule stays the same
even as the number and identities of the neighbors vary across
components.

Theorem~\ref{jt:calibration} allows us to choose the candidate
specifications using data from components outside the evaluation fold
$F_f$ while preserving exact design-unbiasedness. For the variance
comparison, stability analysis, and asymptotic optimality results in
this section, we fix these specifications before observing treatment
assignments and use the same specifications in training and
evaluation.

\Needspace{7\baselineskip}
Before assignment, we also partition the $C$ components into
$K\ge2$ folds containing approximately equal numbers of components,
keeping $K$ fixed as $C$ increases. For each fold $F_f$, we use only
data from components outside $F_f$ to learn
\[
 \underbrace{\widehat A_f=(\widehat a_f,\widehat b_f)^\top}_{\text{common center}}
 \qquad\text{and}\qquad
 \underbrace{\widehat p_f=(\widehat p_{f,1},\ldots,\widehat p_{f,M})^\top}_{\text{combination weights}}.
\]
We compute $\widehat A_f$ by solving \eqref{jt:center}, as described
in Subsection~\ref{jt:common-center}. All candidates that use the
learned center share this fit. We may also use the same training
components to choose the penalty coefficient $\widehat\lambda_f$
for learning $\widehat p_f$ in Step~2. In \eqref{jt:honest}, the same weight
$\widehat p_{f,r}$ multiplies candidate $r$'s estimate $s_{cr}$ for
every component $c\in F_f$. By including candidates with different
reservation rules, we can learn how much weight to assign to estimators
using each rule without committing to a single reservation strategy
in advance.

For a generic common center $A=(a,b)^\top$, we set $\kappa_r=1$ if
at least one corrected score with positive weight in candidate $r$
uses $A$, and $\kappa_r=0$ otherwise.
As defined in Subsection~\ref{jt:reservation-construction}, candidate $r$
estimates the component-specific ATTE $\tau_c$ by averaging its
corrected scores over the outcome units in component $c$,
\[
 s_{cr}(A)=\frac1{n_c}\sum_{i\in I_c}\psi_{ir}(A),
 \qquad n_c=|I_c|.
\]
Suppose first that candidate $r$ uses a single corrected score for
unit $i$. Let $\mathcal V_{ir}$ be its reservation and $q_{ir}$ the
corresponding correction weight in \eqref{jt:reserved}. Write
$\widehat g_{ir}(A)$ and $\widehat\beta_{ir}(A)$ for the local
estimates obtained from the permitted data and, when applicable, $A$.
The corrected score is
\[
 \psi_{ir}(A)=\widehat\beta_{ir}(A)
   +q_{ir}\{Y_i-\widehat g_{ir}(A)-t_i\widehat\beta_{ir}(A)\}.
\]
If candidate $r$ combines several corrected scores for unit $i$, these
scores may differ in their reservations, local estimation procedures,
and use of the common center. We obtain $\psi_{ir}(A)$ by taking their
prespecified convex combination, as illustrated by the partial-reservation
estimator in Subsection~\ref{jt:separation-section}.
We collect the $M$ estimates for component $c$ into
\[
 s_c(A)=(s_{c1}(A),\ldots,s_{cM}(A))^\top\in\mathbb R^M.
\]

\begin{remark}[Learning the degree of borrowing across components]
\label{jt:borrowing-weights}
Motivated by the comparison in Subsection~\ref{jt:choice-of-center},
we may include two versions of the same ridge or graph-based
estimator in the dictionary. The two versions differ only in their
choice of center. Candidate $r$ uses the learned center and candidate
$r'$ uses the zero center.
For fixed data and candidate specifications, the closed-form expressions
in Subsections~\ref{jt:ridge-estimation} and~\ref{jt:graph-estimation}
show that both local estimates are affine in $A$, since they adjust the
common center by linear combinations of the residuals $R_j=Y_j-a-bt_j$
with coefficients independent of $A$. The corrected scores and their
average $s_{cr}(A)$ are therefore also affine in $A$. Since candidate
$r'$ differs from candidate $r$ only in setting the common center to
zero, its component estimate is $s_{cr}(0)$.
For $c\in F_f$, suppose that $\widehat p_{f,r}+\widehat p_{f,r'}>0$
and let $\xi=\widehat p_{f,r}/(\widehat p_{f,r}+\widehat p_{f,r'})$.
Since $s_{cr}(A)$ is affine in $A$, the combined contribution of
candidates $r$ and $r'$ to the inner sum in \eqref{jt:honest} is
\[
 \widehat p_{f,r}s_{cr}(\widehat A_f)
 +\widehat p_{f,r'}s_{cr}(0)
 =(\widehat p_{f,r}+\widehat p_{f,r'})s_{cr}(\xi\widehat A_f).
\]
The learned weights therefore determine how far to shrink the common
center toward zero, separately for each pair of candidates.
\end{remark}

\Needspace{7\baselineskip}
\noindent\textbf{Estimation procedure.}
Our goal is to choose the combination weights to reduce the variance
of $\widehat\tau_{H,\omega}$. To compare the precision of different
convex combinations of the candidate estimators, we examine how their
component estimates $p^\top s_c(A)$ vary across training components.
Working with component averages accounts for the covariances among
corrected scores within each component.
Our approach comprises the following three steps.

\smallskip
\noindent\textbf{Step 1. Computing the candidate estimates for the training components.}
For each evaluation fold $F_f$, we fit $\widehat A_f$ by \eqref{jt:center}
using the $L_f=C-|F_f|\ge2$ components outside $F_f$. We compute
$s_c(\widehat A_f)$ for each training component and scale the estimates
according to the target. For a generic center $A=(a,b)^\top$, we define
\[
 \zeta_c=C\omega_c,\qquad
 u_c(A)=\zeta_c\{s_c(A)-b\boldsymbol1\},\qquad
 \overline u_{-f}(A)=\frac1{L_f}\sum_{c\notin F_f}u_c(A).
\]
For fixed $A$, calibration gives $\mathbb E_{\mathcal D}\{s_{cr}(A)\}=\tau_c$
for every candidate $r$. We subtract the same $b$ from every estimate,
including those with $\kappa_r=0$, and scale by $\zeta_c$. Each entry
of $u_c(A)$ then has expectation $\zeta_c(\tau_c-b)$.
For unequal component weights, subtracting $b$ before scaling also
preserves the learned combination weights under the rule in Step~2
whenever a common shift in exposure slopes changes all candidate
estimates and the fitted slope by the same amount.
For a fixed center and combination, component variances enter the
aggregate variance with weights $\omega_c^2$. Scaling by $\zeta_c$
preserves these relative weights in the training criterion.
The factor $C$ normalizes the component weights to have an average
of one.
For $\tau_{\rm eq}$, $\zeta_c=1$, whereas for $\tau_n$,
$\zeta_c=n_c/(n/C)$.

\Needspace{10\baselineskip}
\smallskip
\noindent\textbf{Step 2. Learning the combination weights.}
We form the sample covariance matrix across the training components,
\begin{equation}
 \widehat G_f(A)=\frac{1}{L_f-1}
  \sum_{c\notin F_f}\{u_c(A)-\overline u_{-f}(A)\}
                     \{u_c(A)-\overline u_{-f}(A)\}^\top.
 \label{jt:criterion}
\end{equation}
We define $\Delta_M=\{p\in\mathbb R^M:p\ge0,\ \boldsymbol1^\top p=1\}$.
We choose a finite, nonnegative penalty coefficient $\widehat\lambda_f$
using only the training components. With $0\log 0=0$, we set
\begin{equation}
 \widehat p_f\in\underset{p\in\Delta_M}{\arg\min}
 \left\{p^\top\widehat G_f(\widehat A_f)p
          +\widehat\lambda_f\sum_{r=1}^M p_r\log p_r\right\}.
 \label{jt:weights}
\end{equation}
The first term, $\widehat V_f(p)=p^\top\widehat G_f(\widehat A_f)p$,
is the sample variance of $p^\top u_c(\widehat A_f)$ across training
components. A positive coefficient on negative entropy
ensures a unique solution and favors more evenly distributed weights
when combinations have similar sample variances. If the coefficient
is zero and there are multiple minimizers, we choose the one of
smallest Euclidean norm, equivalently, the one closest to uniform
weighting. Related approaches to combining estimators include mirror
averaging \citep{juditsky2008} and aggregation of affine estimators
with a relative entropy penalty \citep{dai2014}.

Since the negative entropy ranges from $-\log M$ to zero on $\Delta_M$,
any exact minimizer in \eqref{jt:weights} satisfies
\[
 0\le \widehat V_f(\widehat p_f)-\min_{p\in\Delta_M}\widehat V_f(p)
 \le \widehat\lambda_f\log M.
\]
This bound concerns the training criterion alone. It gives no
finite-sample bound on the variance of the final ATTE estimator.

For $M=1$, the sole candidate receives weight one. For $M>1$, we
prespecify $\delta>0$ and $0<\alpha<1/2$ and set
\[
 \widehat V_{0f}=
       \frac{\operatorname{tr}\{\widehat G_f(\widehat A_f)\}}{M},
 \qquad
 \widehat\lambda_f=\frac{\delta L_f^{-\alpha}}{\log M}\,\widehat V_{0f}.
\]
Here $\widehat V_{0f}$ is the average of the sample variances of the
$M$ scaled candidate estimates across training components. Using this
scale makes $\delta$ dimensionless and leaves the weights unchanged
if we multiply all the scaled candidate estimates by the same nonzero
constant. If $\widehat V_{0f}=0$, every combination has zero training
variance and the tie rule gives each candidate weight $1/M$.

By the bound above, the training variance at an exact solution exceeds
its unpenalized minimum by at most $\delta L_f^{-\alpha}\widehat V_{0f}$.
For illustration, with $\delta=0.1$ and $\alpha=1/4$, this upper bound
is $5\%$ of $\widehat V_{0f}$ when $L_f=16$.

\smallskip
\noindent\textbf{Step 3. Estimating and aggregating component effects.}
We apply the fitted center and weights to each component in $F_f$.
After evaluating all folds, we combine the component estimates using
the target weights,
\[
 T_c=\widehat p_f^\top s_c(\widehat A_f),\quad c\in F_f,
 \qquad
 \widehat\tau_{H,\omega}=\sum_{c=1}^C\omega_c T_c.
\]

Even precise estimates can vary substantially across components
when the true effects differ. Proposition~\ref{jt:criterion-proposition}
shows that we can nevertheless estimate the difference in design
variances between two prespecified combinations from a single
realization of the experiment.

\begin{proposition}[Unbiased estimation of variance differences]
\label{jt:criterion-proposition}
Fix an evaluation fold $F_f$ with $L_f\ge2$ training components
and a deterministic center $A=(a,b)^\top$.
Suppose the component assignments are independent, the prespecified
candidates are calibrated, and each $s_c(A)$ depends only on the
assignments in component $c$ and has finite second moments.
For any fixed $p\in\Delta_M$, we define the training aggregate
\[
 S_{-f}(p;A)
 =\frac1{L_f}\sum_{c\notin F_f}\zeta_c p^\top s_c(A)
 =\frac{C}{L_f}\sum_{c\notin F_f}\omega_c p^\top s_c(A).
\]
Over repeated treatment assignments,
\begin{equation}
 \begin{aligned}
 \mathbb E_{\mathcal D}\{p^\top\widehat G_f(A)p\}
 &=\frac1{L_f}\sum_{c\notin F_f}\zeta_c^2
   \operatorname{Var}_{\mathcal D}\{p^\top s_c(A)\}+h_f(A)\\
 &=L_f\operatorname{Var}_{\mathcal D}\{S_{-f}(p;A)\}+h_f(A),
 \end{aligned}
 \label{jt:criterion-mean}
\end{equation}
where $h_f(A)$ is the sample variance of $\zeta_c(\tau_c-b)$ over
$c\notin F_f$, with divisor~$L_f-1$.
Consequently, for any two fixed combinations $p,q\in\Delta_M$ at the
same center $A$, the statistic
\[
 \frac{p^\top\widehat G_f(A)p-q^\top\widehat G_f(A)q}{L_f}
\]
is design-unbiased for
$\operatorname{Var}_{\mathcal D}\{S_{-f}(p;A)\}
 -\operatorname{Var}_{\mathcal D}\{S_{-f}(q;A)\}$.
\end{proposition}

Calibration makes $h_f(A)$ common to all combinations, so it cancels
in the comparison. For equal component weights, $h_f(A)$ is the sample
variance of the true component effects. We can also compare two
prespecified estimators of $\tau_\omega$ directly. Using all $C$
components in \eqref{jt:criterion} and replacing $L_f$ by $C$ gives
the same result for the full aggregates
$\sum_c\omega_c p^\top s_c(A)$ and $\sum_c\omega_c q^\top s_c(A)$.

This cancellation motivates the sample variance criterion in Step~2.
The identity in \eqref{jt:criterion-mean} need not hold after we
replace $A$ and $p$ by $\widehat A_f$ and $\widehat p_f$ learned
from the same training components. Proposition~\ref{jt:training-risk}
in Subsection~\ref{jt:stability-section} shows that even with the
fitted center, the sample variance approximates the training risk
up to a common additive term, uniformly over $p\in\Delta_M$.

\subsection{Stable Global Learning And Pooled Inference}
\label{jt:stability-section}
We establish conditions under which the learned combination weights
stabilize and pooled confidence intervals for $\tau_\omega$ are
asymptotically valid. We study the prespecified candidates from
Subsection~\ref{jt:learning-weights-section} in a sequence of finite
randomized experiments in which the number of components $C$ tends
to infinity. The inference result
below allows the optimal combination of candidates to differ between
the training and evaluation components. We write $\|\cdot\|$ and
$\|\cdot\|_1$ for the Euclidean and $\ell_1$ norms, respectively.

\begin{assumption}[Independent components and fold sizes]
\label{jt:assumption-design}
The component assignment vectors $Z_{\mathcal J_1},\ldots,Z_{\mathcal J_C}$
are mutually independent. The numbers
of folds $K\ge2$ and candidates $M\ge1$ are fixed as $C$ increases.
The folds are fixed before treatment assignment, and, for some
$\rho>0$ and all sufficiently large $C$,
\[
 \rho\le\frac{|F_f|}{C}\le1-\rho
 \qquad\text{for every fold }f.
\]
\end{assumption}
We note that, although assignments are independent across components,
the estimates $T_c$ can be correlated across folds because each fold
supplies training data for the others. Theorem~\ref{jt:stability}(iii)
accounts for this dependence in establishing the asymptotic validity of the
proposed confidence intervals.

\begin{assumption}[Bounded component contributions]
\label{jt:assumption-target-weights}
The target weights are deterministic, satisfy $\omega_c\ge0$ and
$\sum_{c=1}^C\omega_c=1$, and obey
\[
 \max_{1\le c\le C}\zeta_c
 =\max_{1\le c\le C}C\omega_c\le B_\omega<\infty
\]
uniformly over the sequence of experiments.
\end{assumption}
The condition holds automatically for $\tau_{\rm eq}$. For $\tau_n$,
it requires the largest component size to be at most a fixed multiple
of $n/C$. Yet we recall that exact design-unbiasedness does not
require this bound.

To study the effect of estimating the common center, we introduce
a deterministic reference center $A_f^0=(a_f^0,b_f^0)^\top$ for each
evaluation fold $F_f$. These centers may vary across folds and
experiments. We compare the scores evaluated at $\widehat A_f$ with
those evaluated at $A_f^0$.

\begin{assumption}[Bounded scores and Lipschitz dependence on the center]
\label{jt:assumption-scores}
A fixed compact set $\mathcal A\subset\mathbb R^2$ contains all
reference centers $A_f^0$ and, almost surely, all fitted centers
$\widehat A_f$. For each fixed $A\in\mathcal A$, $s_c(A)$ is a
measurable function only of the assignment record in component $c$
and fixed design information. There is a constant $B_s<\infty$ such
that, for all $A,A'\in\mathcal A$,
\[
 |s_{cr}(A)|\le B_s,\qquad
 |s_{cr}(A)-s_{cr}(A')|\le B_s\|A-A'\|
\]
uniformly over experiments, components, candidates, and assignment
realizations.
\end{assumption}
For ridge and graph-based estimation, the scores are affine
in $A$, as discussed in Remark~\ref{jt:borrowing-weights}. Uniform
bounds on component sizes, outcomes, exposures, inverse reserved
exposure variances, and local estimation weights suffice for both
score bounds on $\mathcal A$. The assumption also allows scores
that depend nonlinearly on $A$.

\begin{assumption}[Accuracy of the common center]
\label{jt:assumption-center}
The fitted centers satisfy
\begin{equation}
 \mathbb E\|\widehat A_f-A_f^0\|^2=O(C^{-1})
 \quad\text{uniformly over the fixed folds}.
 \label{jt:center-rate}
\end{equation}
\end{assumption}
For the regression in \eqref{jt:center}, the reference center $A_f^0$
minimizes the design expectation of the training objective and has
coordinates
\[
 a_f^0=\frac1{L_f}\sum_{c\notin F_f}\frac1{n_c}\sum_{i\in I_c}g_i,
 \qquad
 b_f^0=
 \frac{\displaystyle\sum_{c\notin F_f}\frac1{n_c}
                       \sum_{i\in I_c}v_i\beta_i}
      {\displaystyle\sum_{c\notin F_f}\frac1{n_c}
                       \sum_{i\in I_c}v_i}.
\]
The reference intercept averages the training components' mean
outcomes with equal weights. The reference slope averages the
individual slopes with weights proportional to $v_i/n_c$ for
$i\in I_c$. Neither quantity needs to be known to fit the center.

Under Assumptions~\ref{jt:assumption-design} and~\ref{jt:assumption-scores},
\eqref{jt:center-rate} holds if outcomes and exposures are uniformly
bounded and the training average of the component-specific mean
exposure variances $n_c^{-1}\sum_{i\in I_c}v_i$ stays bounded away
from zero uniformly across folds.

To allow for numerical error in \eqref{jt:weights}, we define the
objective and the gap at the computed weights by
\[
 \widehat J_f(p)=p^\top\widehat G_f(\widehat A_f)p+
              \widehat\lambda_f\sum_{r=1}^M p_r\log p_r,\qquad
 \widehat\eta_f=\widehat J_f(\widehat p_f)
              -\min_{p\in\Delta_M}\widehat J_f(p).
\]
An exact solution has $\widehat\eta_f=0$.

For each fixed $p\in\Delta_M$, we define its \emph{training risk} at
the reference center $A_f^0$ by
\[
 R_f(p)=L_f\operatorname{Var}_{\mathcal D}\{S_{-f}(p;A_f^0)\}.
\]
Let $H_f=\mathbb E_{\mathcal D}\widehat G_f(A_f^0)$. For candidates
calibrated at $A_f^0$, equation~\eqref{jt:criterion-mean} gives
\[
 p^\top H_fp=R_f(p)+h_f(A_f^0).
\]
In Step~2, we use the sample variance
$\widehat V_f(p)=p^\top\widehat G_f(\widehat A_f)p$ evaluated at
the fitted center.

\begin{proposition}[Uniform approximation and excess training risk]
\label{jt:training-risk}
Suppose Assumptions~\ref{jt:assumption-design}--\ref{jt:assumption-center}
hold and the candidates are calibrated at the reference centers.
Then the uniform approximation error satisfies
\[
 \max_f\varepsilon_f=O_p(C^{-1/2}),
 \qquad
 \varepsilon_f=\sup_{p\in\Delta_M}
   \big|\widehat V_f(p)-R_f(p)-h_f(A_f^0)\big|.
\]
For any finite $\widehat\lambda_f\ge0$ and computed weights
$\widehat p_f\in\Delta_M$ with optimization gap $\widehat\eta_f$,
\[
 0\le R_f(\widehat p_f)-\min_{p\in\Delta_M}R_f(p)
 \le 2\varepsilon_f+\widehat\lambda_f\log M+\widehat\eta_f.
\]
Consequently, if $\max_f(\widehat\lambda_f+\widehat\eta_f)\to_p0$,
the maximum excess training risk across folds converges to zero in
probability.
\end{proposition}

In $R_f(\widehat p_f)$, we evaluate the deterministic risk function
at the selected weights, holding them fixed in the variance calculation.
For an exact solution with the penalty rule
in Step~2, the excess training risk is $O_p(C^{-\alpha})$ uniformly
over folds.

Different combinations can have nearly equal training risks.
To control how much the learned weights themselves vary across
assignments, we impose the following additional conditions.

\begin{assumption}[Training information, penalty choice, and optimization accuracy]
\label{jt:assumption-optimization}
\textup{(i)} For every fold $f$, the fitted center $\widehat A_f$,
the coefficient $0\le\widehat\lambda_f<\infty$, and the weights
$\widehat p_f\in\Delta_M$ are measurable with respect to the training
record $\mathcal H_f=\sigma(Z_{\mathcal J_d}:d\notin F_f)$.

\textup{(ii)} There are deterministic reference coefficients
$\lambda_f^\circ>0$, possibly varying with $C$, such that, for
$\lambda_{\min,C}^\circ=\min_f\lambda_f^\circ$,
\[
 \sqrt C\,\lambda_{\min,C}^\circ\longrightarrow\infty,\qquad
 \max_f\left|\frac{\widehat\lambda_f}{\lambda_f^\circ}-1\right|
           \longrightarrow_p0.
\]

\textup{(iii)} For a deterministic $\eta_C=o(\lambda_{\min,C}^\circ)$,
$\max_f\widehat\eta_f\le\eta_C$ almost surely.
\end{assumption}
Part~(i) preserves calibration by excluding the evaluation fold from
training. In part~(ii), the reference penalties must dominate the
$C^{-1/2}$ fluctuations in the estimated covariance matrices but need
not vanish. Part~(iii) limits the optimization error relative to the
smallest reference penalty.

Under Assumptions~\ref{jt:assumption-design}--\ref{jt:assumption-center},
the penalty rule in Step~2 with $M>1$ satisfies
Assumption~\ref{jt:assumption-optimization}(ii) if
\[
 \liminf_{C\to\infty}\min_{1\le f\le K}
       \frac{\operatorname{tr}(H_f)}{M}>0.
\]
The prespecified penalty $\widehat\lambda_f=\lambda_0 L_f^{-\alpha}$
with $\lambda_0>0$ and $0<\alpha<1/2$ satisfies part~(ii) without
this lower bound. For either choice, a deterministic upper bound
$\eta_C=o(C^{-\alpha})$ on the optimization gaps suffices for
part~(iii).

We define the reference weights by
\[
 p_f^*=\underset{p\in\Delta_M}{\arg\min}
 \left\{p^\top H_fp+\lambda_f^\circ\sum_{r=1}^M p_r\log p_r\right\}.
\]
These reference weights are deterministic but may vary across folds
and experiments. Positive semidefiniteness of $H_f$ and $\lambda_f^\circ>0$ ensure
uniqueness. Since $h_f(A_f^0)$ is constant
in $p$, replacing $p^\top H_fp$ by $R_f(p)$ leaves the minimizer
unchanged. We define the reference scores, their aggregate, and the
error due to learning by
\[
 T_c^*=(p_f^*)^\top s_c(A_f^0)\ (c\in F_f),\quad
 \widehat\tau_{*,\omega}=\sum_c\omega_cT_c^*,\qquad
 R_C=\widehat\tau_{H,\omega}-\widehat\tau_{*,\omega}.
\]
With deterministic centers and weights, the reference scores $T_c^*$
are independent across components and have mean $\tau_c$ by calibration.

\begin{assumption}[Limits of variance and effect heterogeneity]
\label{jt:assumption-variance-limits}
For finite constants $v>0$ and $d\ge0$, the scaled reference
variance and the weighted heterogeneity in component effects satisfy
\[
 \begin{aligned}
 \textup{(i)}\quad &v_C=\frac1C\sum_c\zeta_c^2
                   \operatorname{Var}_{\mathcal D}(T_c^*)\longrightarrow v,\\
 \textup{(ii)}\quad &d_C=\frac1C\sum_c\zeta_c^2
                   (\tau_c-\tau_\omega)^2\longrightarrow d.
 \end{aligned}
\]
\end{assumption}
Part~(i) requires the scaled variance of the reference estimator
to approach a positive limit. Part~(ii) describes the contribution
of heterogeneity in component effects to the pooled variance estimator.

To quantify the contribution of penalty selection to the error bound
below, we define
\[
 D_C=\max_f\mathbb E\min\!\left\{1,
              \left(\frac{\widehat\lambda_f}{\lambda_f^\circ}-1\right)^2
                               \right\}.
\]

\begin{theorem}[Global stability and pooled component inference]
\label{jt:stability}
Suppose Assumptions~\ref{jt:assumption-design}--\ref{jt:assumption-optimization}
hold and the candidates are calibrated for every fixed $A\in\mathcal A$.

\textup{(i) Stability and asymptotic equivalence.}
The learned weights satisfy
$\max_f\mathbb E\|\widehat p_f-p_f^*\|_1^2\to0$. Moreover,
\begin{equation}
 C\mathbb E R_C^2\longrightarrow0,\qquad
 \frac1C\sum_c\mathbb E(T_c-T_c^*)^2\longrightarrow0.
 \label{jt:equivalence}
\end{equation}
For some constant $B_{\rm stab}<\infty$ and all sufficiently large $C$,
\begin{equation}
 C\mathbb E R_C^2\le B_{\rm stab}\left\{C^{-1}
       +\frac1{C(\lambda_{\min,C}^\circ)^2}
       +\frac{\eta_C}{\lambda_{\min,C}^\circ}+D_C\right\}.
 \label{jt:remainder-bound}
\end{equation}

\textup{(ii) Asymptotic normality and variance.}
If Assumption~\ref{jt:assumption-variance-limits}(i) also holds, then
\[
 \sqrt C(\widehat\tau_{H,\omega}-\tau_\omega)\rightsquigarrow N(0,v),
 \qquad
 C\operatorname{Var}_{\mathcal D}(\widehat\tau_{H,\omega})\longrightarrow v.
\]

\textup{(iii) Pooled variance estimation and confidence intervals.}
If both parts of Assumption~\ref{jt:assumption-variance-limits} hold, the
pooled variance estimator
\begin{equation}
 \widehat V_{{\rm pool},\omega}=
   \frac C{C-1}\sum_c\omega_c^2(T_c-\widehat\tau_{H,\omega})^2
 \label{jt:pooled}
\end{equation}
satisfies $C\widehat V_{{\rm pool},\omega}\to_p v+d$.
For $0<\alpha_{\rm sig}<1$, let $\Phi$ be the standard normal
distribution function, $z_u$ its $u$-quantile, and $t_{\nu,u}$ the
$u$-quantile of the Student $t$ distribution with $\nu$ degrees of freedom.
The interval $\widehat\tau_{H,\omega}\pm
 t_{C-1,1-\alpha_{\rm sig}/2}\sqrt{\widehat V_{{\rm pool},\omega}}$ has limiting coverage
\[
 2\Phi\!\left(z_{1-\alpha_{\rm sig}/2}\sqrt{1+d/v}\right)-1\ \ge\ 1-\alpha_{\rm sig}.
\]
\end{theorem}

As the number of independent components grows, learning the common
centers and combination weights contributes negligible error at the
$C^{-1/2}$ scale. The independent reference scores therefore determine
the estimator's asymptotic uncertainty. The scaled design variance tends
to $v$, whereas the scaled pooled estimate tends to $v+d$. The interval
is asymptotically exact when $d=0$ and conservative when $d>0$.

For both $\tau_{\rm eq}$ and $\tau_n$, equal component effects imply
$d=0$ even when component sizes differ. The Student critical values
are justified asymptotically. The studentized estimator need not
have a Student distribution in finite samples.

The four terms in \eqref{jt:remainder-bound} account for estimation
of the center, sampling variation in the covariance matrix, optimization
error, and selection of the penalty, respectively.

\begin{remark}[Data-dependent penalties and inference]
\label{jt:penalty-stability}
Even if two penalties have the same rate, choosing between them
using training data can invalidate the normal approximation.
For example, a choice between $L_f^{-1/4}$ and $2L_f^{-1/4}$
can violate Assumption~\ref{jt:assumption-optimization}(ii) if both
options retain positive limiting probabilities. When training and
evaluation risks disagree, the learned weights can then remain
unstable and coverage can fall below the nominal level.
\end{remark}

\subsection{Asymptotic Optimality Of Learned Candidate Combinations}
\label{jt:transport-section}
Proposition~\ref{jt:training-risk} shows that the learned combination
approximately minimizes the training risk when the penalties and
optimization gaps vanish. We now give conditions under which the final
ATTE estimator attains the smallest limiting scaled mean squared error
among fixed convex combinations of the prespecified candidates.
The learned weights themselves need not stabilize.

For a fixed vector $p\in\Delta_M$ used in every fold, we define the
reference estimator and the pooled covariance matrix by
\[
 \widehat\tau_{{\rm ref},\omega}(p)
 =\sum_{f=1}^K\sum_{c\in F_f}\omega_c p^\top s_c(A_f^0),
 \qquad
 \overline\Gamma_C
 =\frac1C\sum_{f=1}^K\sum_{c\in F_f}
   \zeta_c^2\operatorname{Cov}_{\mathcal D}\{s_c(A_f^0)\}.
\]
Since the reference centers are deterministic and the component
assignments are independent,
$C\operatorname{Var}_{\mathcal D}\{\widehat\tau_{{\rm ref},\omega}(p)\}
=p^\top\overline\Gamma_Cp$. We write $\|\cdot\|_{\max}$ for the
largest absolute matrix entry.

\begin{assumption}[Convergence of the pooled evaluation covariance]
\label{jt:assumption-heldout-risk}
For a fixed positive semidefinite matrix $\Gamma\in\mathbb R^{M\times M}$,
\begin{equation}
 \|\overline\Gamma_C-\Gamma\|_{\max}\longrightarrow0.
 \label{jt:heldout-covariance-limit}
\end{equation}
\end{assumption}
Only the pooled covariance must converge. The covariance matrices
of the individual folds may differ and need not have limits.
We define the limiting pooled evaluation risk and its minimum by
\[
 R(p)=p^\top\Gamma p,\qquad v_*=\min_{p\in\Delta_M}R(p).
\]

\begin{assumption}[Agreement of training and pooled evaluation excess risks]
\label{jt:assumption-risk-transport}
For the training risks $R_f$ defined in
Subsection~\ref{jt:stability-section},
\begin{equation}
 \max_f\sup_{p\in\Delta_M}
 \left|\left\{R_f(p)-\min_{q\in\Delta_M}R_f(q)\right\}
       -\{R(p)-v_*\}\right|\longrightarrow0.
 \label{jt:transport-condition}
\end{equation}
\end{assumption}
Assumption~\ref{jt:assumption-risk-transport} requires the excess
risk on each training set to approximate the limiting pooled evaluation
excess risk uniformly over combinations. Consequently, any combination
that nearly minimizes the training risk also nearly minimizes $R$,
even if the minimizing weights differ.

\begin{theorem}[Asymptotic optimality and inference]
\label{jt:transport}
Suppose the candidates are calibrated for every fixed $A\in\mathcal A$
and Assumptions~\ref{jt:assumption-design}--\ref{jt:assumption-scores},
\ref{jt:assumption-optimization}(i), and
\ref{jt:assumption-heldout-risk}--\ref{jt:assumption-risk-transport}
hold. Suppose also that
\[
 \max_f\|\widehat A_f-A_f^0\|\longrightarrow_p0,\qquad
 \max_f(\widehat\lambda_f+\widehat\eta_f)\longrightarrow_p0.
\]

\textup{(i) Asymptotic equivalence and optimality.}
For any fixed minimizer $p^\circ$ of $R$ over $\Delta_M$, we write
$\widehat\tau_{\circ,\omega}=\widehat\tau_{{\rm ref},\omega}(p^\circ)$.
Then
\begin{equation}
 \begin{gathered}
 C\mathbb E_{\mathcal D}
    [(\widehat\tau_{H,\omega}-\widehat\tau_{\circ,\omega})^2]
       \longrightarrow0,\\
 C\mathbb E_{\mathcal D}[(\widehat\tau_{H,\omega}-\tau_\omega)^2]
 =C\operatorname{Var}_{\mathcal D}(\widehat\tau_{H,\omega})
 \longrightarrow v_*.
 \end{gathered}
 \label{jt:oracle-risk}
\end{equation}
These conclusions allow multiple minimizers and $v_*=0$.

\textup{(ii) Asymptotic normality.}
If $v_*>0$, then
$\sqrt C(\widehat\tau_{H,\omega}-\tau_\omega)
\rightsquigarrow N(0,v_*)$.

\textup{(iii) Pooled variance estimation and confidence intervals.}
Under Assumption~\ref{jt:assumption-variance-limits}(ii), the pooled
variance estimator in \eqref{jt:pooled} satisfies
$C\widehat V_{{\rm pool},\omega}\to_p v_*+d$.
If also $v_*>0$, the confidence interval in
Theorem~\ref{jt:stability}(iii) has the limiting coverage given there
with $v=v_*$.
\end{theorem}

The key to part~(i) is that for any $p\in\Delta_M$,
\[
 (p-p^\circ)^\top\Gamma(p-p^\circ)\le R(p)-v_*.
\]
The left-hand side is the limiting scaled variance of the difference
between the reference estimators using $p$ and $p^\circ$. When the
excess risk is small, the two estimators therefore differ little in
mean square even if their weight vectors are far apart. This explains why
Theorem~\ref{jt:transport} dispenses with
Assumption~\ref{jt:assumption-optimization}(ii)--(iii).
It also requires only consistency of the fitted centers in place of
the rate in Assumption~\ref{jt:assumption-center}.

\begin{remark}[Choice of the penalty coefficient]
\label{jt:optimality-penalty}
Under the other conditions of Theorem~\ref{jt:transport}, we may
choose any nonnegative penalty coefficient using only the training
data, provided both the penalty coefficient and the optimization gap
vanish in probability. For $M>1$, the formula in Step~2 ensures that
the penalty coefficient converges to zero for every fixed $\alpha>0$,
even if the population variance scale tends to zero.
The restriction $\alpha<1/2$ in Step~2 supports
the weight stability analysis in Theorem~\ref{jt:stability}.
\end{remark}

To illustrate when Assumptions~\ref{jt:assumption-heldout-risk}
and~\ref{jt:assumption-risk-transport} hold, suppose there are
finitely many component types and each type has the same limiting
proportion in every fold. Both assumptions then hold if all reference
centers $A_f^0$ converge to the same $A^0$ and, within each type,
$\operatorname{Cov}_{\mathcal D}\{s_c(A^0)\}$ and $\zeta_c$
converge uniformly to type-specific limits.
A type may depend on the mean outcomes and exposure slopes as well
as the assignment design, network structure, and component size.
Balancing observed sizes or network summaries alone therefore does
not ensure agreement of excess risks.

Under Theorem~\ref{jt:transport}, the learned estimator and the best
fixed combination both have mean squared error $v_*/C+o(C^{-1})$,
even when the fixed combination uses the fitted centers. If $v_*=0$,
both risks are $o(C^{-1})$ and may decay at different rates.
For the same target and centering rules, the learned estimator's
limiting scaled risk is at most that of the best fixed combination in
any nonempty prespecified subset of the dictionary. Adding candidates
can nevertheless increase finite-sample risk. The comparison does not extend to
estimators outside the dictionary.

\section{Conclusion}\label{sec:conclusion}
In randomized experiments, interference arises when the treatment
assigned to one unit can affect the outcomes of other units. We have
shown that, even when two outcome units share intervention neighbors,
one unit's outcome can help estimate the other's exposure slope
without compromising exact design-unbiasedness. The key is to reserve
blocks that generate variation in the outcome unit's exposure and to
use only information unaffected by the reserved assignments for local
estimation. Removing blocks from a reservation can make more outcomes available for
local estimation but leaves less exposure variation for correction. Our
conditional mean squared error decomposition quantifies this tradeoff
for each corrected score. For independent Bernoulli assignments, we
show when local ridge adjustment with full reservation reduces the
variance of the ATTE estimator relative to ERL. A weighted average over
partial reservations then reduces variance further. With independent interference components, we preserve exact
design-unbiasedness by learning the common center and combination
weights outside each evaluation fold. Under our stability conditions,
pooled confidence intervals are asymptotically valid, although
heterogeneity in component effects can make them conservative.
Under separate conditions linking training and evaluation
risks, the learned estimator attains the smallest limiting scaled mean
squared error among fixed convex combinations of the prespecified
candidates.

\bibliographystyle{plainnat}
\bibliography{references}
\end{document}